\pdfoutput=1
\documentclass{jfm}

\usepackage{graphicx}
\usepackage{amsmath,amssymb}
\usepackage{natbib}
\usepackage{xcolor}
\usepackage{booktabs}
\usepackage{placeins}
\usepackage{hyperref}

\hypersetup{
  colorlinks = true,
  urlcolor   = blue,
  citecolor  = black,
  linkcolor  = blue,
  pdftitle   = {An elliptic-blending Reynolds-stress model with a regular wall-vanishing scale variable},
  pdfauthor  = {Zifei Yin}
}

\providecommand{\Ma}{\mbox{\textit{Ma}}}
\useAMSsubequations
\def\pagelimitfooter{}
\def\absfooterflag{}

\shorttitle{Elliptic-blending Reynolds-stress model with a regular scale variable}
\shortauthor{Z. Yin}

\title{An elliptic-blending Reynolds-stress model with a regular wall-vanishing scale variable}

\author{Zifei Yin\corresp{\email{yinzifei@sjtu.edu.cn}}}

\affiliation{School of Aeronautics and Astronautics, Shanghai Jiao Tong University, Shanghai~200240, PR~China}

\begin{document}

\maketitle

\begin{abstract}
The elliptic-blending Reynolds-stress model ($\varepsilon$-EBRSM) captures near-wall kinematic blocking through a non-local Helmholtz equation, yet transporting $\varepsilon$ imposes a non-zero wall condition tied to the turbulence kinetic energy, near-wall coupling stiffness and a quadratic buffer-layer source. Here we formulate a regularized closure ($\omega_0$-EBRSM) that replaces $\varepsilon$ with a regular scale variable $\omega_0$ so that all turbulence variables vanish at solid walls. Retaining the elliptic-blending stress equations, an algebraic wall-distance mapping with a single-parameter exponential cutoff recovers the exact viscous-sublayer dissipation limit using local kinematic viscosity. Reusing the existing elliptic-blending parameter removes the quadratic buffer-layer source while preserving the outer equilibrium behaviour and semi-local inner-wall scaling. The model is evaluated across eight canonical, separated and high-speed flows against $\varepsilon$-EBRSM, SSG/LRR-$\omega$ and reference data. Compared with SSG/LRR-$\omega$, $\omega_0$-EBRSM removes near-wall grid sensitivity while retaining the near-wall stress anisotropy and three-dimensional diffuser separation topology of elliptic blending. Compared with $\varepsilon$-EBRSM, it improves fine-mesh iterative stability without artificial stabilization and maintains closer velocity profiles with lower skin-friction drift on cooled hypersonic walls. Its non-equilibrium scale transport also differs from $\varepsilon$-EBRSM, shortening separated recirculation zones, altering post-reattachment skin-friction recovery and advancing relaminarization on stabilized rotating channel walls.
\end{abstract}

\vbox{\centerline{\rule[4pt]{30pc}{.4pt}}}\vskip 24pt

\section{Introduction}\label{sec:intro}

Reynolds-stress models (RSMs) solve transport equations for the individual Reynolds-stress components. Because production is exact, they respond to streamline curvature, frame rotation and secondary motions of the second kind without ad hoc eddy-viscosity corrections \citep{launder1975,speziale1991}. Near a smooth solid wall, however, the closure must represent kinematic blocking of wall-normal fluctuations and satisfy the viscous-sublayer dissipation limit $\varepsilon \to 2\nu k/y^2$ \citep{durbin1993,jakirlic2002}.

Near-wall RSMs take two main forms. Closures based on $\omega$, such as SSG/LRR-$\omega$ \citep{cecora2015,eisfeld2016}, avoid elliptic equations and converge reliably in aerodynamic computations, but the standard $k$--$\omega$ wall asymptote mismatches the sublayer stress balance, and the closure lacks elliptic wall blocking and two-component wall dissipation. Consequently, streamwise normal stress departs from $O(y^2)$ scaling, its buffer-layer peak is strongly under-predicted \citep{sporschill2022}, wall friction remains sensitive to near-wall grid spacing and the wall-condition factor \citep{durbin2026omega}, and standard $\omega$ transport equations lose semi-local consistency across strong density gradients in cooled-wall compressible boundary layers \citep{huang1995,hasan2025,yin2026compressibility}. Elliptic relaxation \citep{durbin1991,durbin1993} and its single-equation simplification, the elliptic-blending Reynolds-stress model \citep[$\varepsilon$-EBRSM;][]{manceau2002,manceau2015}, resolve wall blocking and sublayer anisotropy through a Helmholtz equation for a blending parameter $\alpha \in [0, 1]$ between a two-component wall limit and a quasi-homogeneous outer pressure--strain model, and maintain semi-local sublayer scaling when $\varepsilon|_w = 2\nu k/y^2$ is evaluated with local kinematic viscosity $\nu = \bar{\mu}/\bar{\rho}$.

The use of $\varepsilon$ as the scale variable, however, introduces near-wall $k$--$\varepsilon$ coupling and an empirical buffer-layer nonlinearity. The non-zero wall condition ties wall dissipation directly to $k$ with $O(y^{-2})$ gain, which can destabilize segregated iteration on fine near-wall meshes and has motivated solver-side diagonal relaxation; in unstructured computations, anisotropic stress diffusion has also motivated isotropic-diffusion simplifications \citep{lardeau2014,manceau2015}. Buffer-layer dissipation in $\varepsilon$-EBRSM also relies on an empirical production-ratio factor $A_1$ that makes the $\varepsilon$ source quadratic in production. Classical zero-wall-value dissipation splittings, including modified dissipation \citep{launder1974,chien1982} and homogeneous dissipation \citep{jakirlic2002}, share the goal of vanishing wall boundary values, yet do not cleanly decouple $\varepsilon/k$ from $k$ in elliptic-blending closures: subtracting the sublayer wall term directly leaves $\tilde{\varepsilon}/k$ as a ratio of wall-vanishing fields without an outer decay cutoff and requires low-$\Rey_t$ damping functions \citep{chien1982}, whereas gradient- or Laplacian-based splits couple the scale equation back to near-wall derivatives of $k$ and break semi-local wall invariance. Conversely, elliptic blending has been combined with a conventional $\omega$ equation in two-equation lag models \citep{biswas2019}, and alternative scale transformations such as $g = \omega^{-1/2}$ \citep{togiti2015} and $\ln\omega$ \citep{eisfeld2022} ease near-wall numerical stiffness in SSG/LRR-$\omega$; however, transforming the same singular $k$--$\omega$ equation preserves its mismatched sublayer asymptote, missing wall blocking and cooled-wall diffusive-balance error.

Recently, wall-vanishing reformulations of the $\omega$ equation have been developed for two-equation closures: \citet{chedevergne2025} proposed an additive regularization based on the wall-stress coordinate $y^+$, and \citet{durbin2026omega} reformulated the $k$--$\omega$ model in terms of a regular variable $\omega_0$ vanishing on solid walls with an algebraic mapping that avoids wall-reference parameters and preserves high-Mach-number inner scaling. Here we extend the latter representation to the elliptic-blending Reynolds-stress closure to construct $\omega_0$-EBRSM, aiming for homogeneous Dirichlet wall conditions and analytical $k$--$\varepsilon$ decoupling without sacrificing the near-wall anisotropy or cold-wall accuracy of $\varepsilon$-EBRSM. Relative to \citet{durbin2026omega}, the wall mapping is adapted to the exact two-component sublayer asymptote using local kinematic viscosity. Its exponential cutoff is controlled by a local wall-distance parameter rather than friction velocity, so it stays regular across separation and semi-locally invariant under property variations while leaving near-wall stress blocking to the elliptic equation for $\alpha$. Within the full six-stress closure, the existing cubic elliptic-blending factor $\alpha^3$ also blends linear scale production and positive cross-diffusion, eliminating the quadratic $A_1$ source without introducing a separate zonal blending function.

Section~\ref{sec:formulation} presents the governing equations, constants and numerical implementation, and \S\,\ref{sec:theory} analyses near-wall asymptotics, $k$--$\varepsilon$ decoupling, non-equilibrium relation to the $\varepsilon$ equation and semi-local scaling. Canonical wall-bounded flows, including near-wall grid independence and segregated Picard stability, are evaluated in \S\,\ref{sec:channel}, secondary and separated incompressible flows in \S\,\ref{sec:incomp}, and supersonic and hypersonic boundary layers in \S\,\ref{sec:comp}. Section~\ref{sec:discussion} discusses buffer-layer calibration, non-equilibrium scale transport, the role of the scale representation and numerical robustness across solvers, and \S\,\ref{sec:conclusions} summarizes the conclusions.

\section{Model formulation}\label{sec:formulation}

The governing equations are written in Favre-averaged form to cover both incompressible and compressible flows; overbars and tildes vanish in the constant-density limit, and tildes on scalar turbulence quantities are omitted for brevity.

\subsection{Elliptic-blending Reynolds-stress equations}\label{sec:rsm_eqns}

The transport equations for the six Favre-averaged Reynolds-stress components $\tilde{R}_{ij} = \widetilde{u_i'' u_j''}$, with turbulent kinetic energy $k = \tfrac{1}{2}\tilde{R}_{mm}$, follow \citet{manceau2015}:
\begin{align}\label{eq:R_eqn}
  \frac{\partial(\bar{\rho}\tilde{R}_{ij})}{\partial t}
  + \frac{\partial(\bar{\rho}\tilde{U}_k \tilde{R}_{ij})}{\partial x_k}
  &= \bar{\rho} P_{ij}
  + \bar{\rho}(\Phi_{ij} - \varepsilon_{ij}) \nonumber\\
  &\quad + \frac{\partial}{\partial x_k}\!\left[\left(\bar{\mu}\delta_{kl} + \bar{\rho}\frac{C_\mu^{\mathrm{EB}}}{\sigma_k}\tau \tilde{R}_{kl}\right)\frac{\partial \tilde{R}_{ij}}{\partial x_l}\right].
\end{align}
Here turbulent transport is closed with the generalized gradient diffusion hypothesis \citep[GGDH;][]{daly1970}, explicit compressibility terms such as pressure--dilatation, dilatational dissipation and pressure--velocity coupling are omitted under Morkovin's hypothesis (\S\,\ref{sec:comp}), and the exact production tensor and kinetic-energy production rate are
\[
  P_{ij} = -\left(\tilde{R}_{ik}\frac{\partial\tilde{U}_j}{\partial x_k} + \tilde{R}_{jk}\frac{\partial\tilde{U}_i}{\partial x_k}\right),
  \qquad
  P = \tfrac{1}{2}P_{mm}.
\]
To prevent the turbulent time and length scales from vanishing near walls, the Kolmogorov lower bounds are used:
\begin{equation}\label{eq:scales}
  \tau = \max\!\left(\frac{k}{\varepsilon},\; C_T\sqrt{\frac{\nu}{\varepsilon}}\right),
  \qquad
  L = C_L \max\!\left(\frac{k^{3/2}}{\varepsilon},\; C_\eta \frac{\nu^{3/4}}{\varepsilon^{1/4}}\right),
\end{equation}
where $\nu = \bar{\mu}/\bar{\rho}$ is the local kinematic viscosity.

Non-local wall blocking is represented through the scalar Helmholtz equation
\begin{equation}\label{eq:alpha_eqn}
  \alpha - L^2 \nabla^2 \alpha = 1, \qquad \alpha|_w = 0,
\end{equation}
whose gradient defines the wall-normal unit vector $\boldsymbol{n} = \nabla\alpha / |\nabla\alpha|$. Pressure--strain redistribution and dissipation are blended between their wall and quasi-homogeneous limits through $\alpha^3$:
\begin{equation}\label{eq:blend}
  \Phi_{ij} - \varepsilon_{ij} = (1 - \alpha^3)\left(\Phi_{ij}^w - \varepsilon_{ij}^w\right) + \alpha^3\left(\Phi_{ij}^h - \varepsilon_{ij}^h\right).
\end{equation}
Near the wall, where $\alpha \to 0$,
\begin{equation}\label{eq:wall_phi_eps}
  \Phi_{ij}^w = -5\frac{\varepsilon}{k}\left[\tilde{R}_{ik} n_j n_k + \tilde{R}_{jk} n_i n_k - \tfrac{1}{2}\tilde{R}_{kl} n_k n_l \left(n_i n_j + \delta_{ij}\right)\right],
  \qquad
  \varepsilon_{ij}^w = \frac{\varepsilon}{k}\tilde{R}_{ij},
\end{equation}
which enforces the two-component balance as $y \to 0$. Far from walls, where $\alpha \to 1$, dissipation is isotropic, $\varepsilon_{ij}^h = \tfrac{2}{3}\varepsilon\delta_{ij}$, and the pressure--strain correlation uses the quasi-linear SSG form of \citet{manceau2015}, which omits the quadratic slow return-to-isotropy term of \citet{speziale1991}:
\begin{align}\label{eq:ssg}
  \Phi_{ij}^h &= -\left(g_1 \varepsilon + g_1^* P\right) b_{ij}
    + \left(g_3 - g_3^*\sqrt{b_{mn}b_{mn}}\right) k S_{ij}^d \nonumber\\
  &\quad + g_4 k \left(b_{ik} S_{jk}^d + b_{jk} S_{ik}^d - \tfrac{2}{3} b_{mn} S_{mn}^d \delta_{ij}\right)
    + g_5 k \left(b_{ik} W_{jk} + b_{jk} W_{ik}\right),
\end{align}
where the anisotropy, rotation and traceless strain-rate tensors are
\begin{gather*}
  b_{ij} = \frac{\tilde{R}_{ij}}{2k} - \tfrac{1}{3}\delta_{ij},
  \qquad
  W_{ij} = \tfrac{1}{2}\!\left(\frac{\partial\tilde{U}_i}{\partial x_j} - \frac{\partial\tilde{U}_j}{\partial x_i}\right), \\
  S_{ij}^d = \tfrac{1}{2}\!\left(\frac{\partial\tilde{U}_i}{\partial x_j} + \frac{\partial\tilde{U}_j}{\partial x_i}\right) - \tfrac{1}{3}\frac{\partial\tilde{U}_m}{\partial x_m}\delta_{ij}.
\end{gather*}
The traceless strain rate $S_{ij}^d$ ensures $\mathrm{tr}\,\Phi^h = 0$ in compressible flow.

Near a smooth wall where $\alpha \to 0$, the viscous-sublayer balance of (\ref{eq:R_eqn}) and (\ref{eq:wall_phi_eps}) requires $\varepsilon \to 2\nu k/d^2$ as the Euclidean distance $d$ to the nearest solid wall vanishes so that tangential stresses scale as $O(d^2)$ (\S\,\ref{sec:nearwall}). Throughout this paper, $\varepsilon$-EBRSM denotes the cubic-blended, full-GGDH formulation of \citet{manceau2015}; its dissipation equation is
\begin{equation}\label{eq:eps_ebrsm}
  \frac{\partial(\bar{\rho}\varepsilon)}{\partial t}
  + \frac{\partial(\bar{\rho}\tilde{U}_k \varepsilon)}{\partial x_k}
  = \bar{\rho}\,\frac{C_{\varepsilon 1}' P - C_{\varepsilon 2}\varepsilon}{\tau}
  + \frac{\partial}{\partial x_k}\!\left[\left(\bar{\mu}\delta_{kl} + \bar{\rho}\frac{C_\mu^{\mathrm{EB}}}{\sigma_\varepsilon}\tau \tilde{R}_{kl}\right)\frac{\partial \varepsilon}{\partial x_l}\right],
\end{equation}
with $C_{\varepsilon 1}' = C_{\varepsilon 1}[1 + A_1(1 - \alpha^3)P/\varepsilon]$, constants $C_{\varepsilon 1} = 1.44$, $C_{\varepsilon 2} = 1.83$, $A_1 = 0.065$ and $\sigma_\varepsilon = 1.15$, and the wall condition $\varepsilon|_w = 2\nu \lim_{y\to 0} k/y^2$.

\subsection{Regular-scale mapping and the \texorpdfstring{$\omega_0$}{omega0} transport equation}\label{sec:omega0_eqn}

With $\varepsilon = \beta^* k\omega$, the sublayer balance $\varepsilon \to 2\nu k/d^2$ fixes the wall asymptote at $\omega \to 2\nu/(\beta^* d^2)$, replacing the $k$--$\omega$ asymptote $6\nu/(\beta_1 d^2)$ \citep{wilcox1988} used by \citet{durbin2026omega}. Following that formulation, we split off the wall asymptote from a regular variable $\omega_0$ satisfying $\omega_0|_w = 0$:
\begin{equation}\label{eq:mapping}
  \omega = \omega_0 + \Delta(\omega_0, d, \nu),
  \qquad
  \Delta \equiv \frac{2\nu}{\beta^* d^2}\exp(-AX),
  \qquad
  X \equiv \frac{\omega_0 d^2}{\nu},
\end{equation}
so that
\begin{equation}\label{eq:eps_def}
  \varepsilon = \beta^* k\,\omega = \beta^* k\,\omega_0 + \frac{2\nu k}{d^2}\exp(-AX).
\end{equation}
Preserving the elliptic-blending coefficient $2/\beta^*$ maintains $k \sim y^2$ and finite wall dissipation as required by the Kolmogorov bounds (\ref{eq:scales}). The single-parameter cutoff $\exp(-AX)$ of \citet{durbin2026omega} satisfies four properties: it equals unity with finite slope at $X = 0$, delaying the leading correction to $2\nu/d^2$ by three orders to $O(y)$ (\S\,\ref{sec:nearwall}); it keeps $\omega(\omega_0)$ strictly monotonic for $A < \beta^*/2$; it decays rapidly so that $\omega \to \omega_0$ beyond the buffer layer; and it depends solely on $X = \omega_0 d^2/\nu$, avoiding friction velocity and preserving semi-local invariance (\S\,\ref{sec:semilocal}). We prescribe $\omega_0|_w = 0$ rather than the wall-stress condition of \citet{durbin2026omega}, since (\ref{eq:scales}) already keeps $\tau$ finite at the wall. Unlike wall-distance-free $\varepsilon$-EBRSM, (\ref{eq:mapping}) introduces the nearest-wall Euclidean distance $d$ for scale reconstruction while retaining the elliptic equation (\ref{eq:alpha_eqn}) for stress blocking and the wall-normal unit vector $\boldsymbol{n}$; geometric implications at corners and in complex geometries are examined in \S\,\ref{sec:duct} and \S\,\ref{sec:disc_num}.

Following \citet{durbin2026omega}, $\omega_0$ is governed directly by a regular transport equation whose outer limit, where $\alpha \to 1$ and $\Delta \to 0$, matches the transformed $\varepsilon$ equation (\S\,\ref{sec:edge}), fixing
\[
  \alpha_{\omega,2} = C_{\varepsilon 1} - 1,
  \qquad
  \beta_\omega = \beta^*(C_{\varepsilon 2} - 1),
  \qquad
  \sigma_\omega = \sigma_\varepsilon,
  \qquad
  C_{cd} = 2.0,
\]
apart from diffusion remainders analysed in \S\,\ref{sec:edge}. Reusing the cubic elliptic factor $\alpha^3$ of (\ref{eq:blend}) to blend near-wall production and suppress near-wall cross-diffusion \citep{menter1994} gives
\begin{align}\label{eq:omega0_eqn}
  \frac{\partial(\bar{\rho}\omega_0)}{\partial t}
  + \frac{\partial(\bar{\rho}\tilde{U}_k \omega_0)}{\partial x_k}
  &= \bar{\rho}\,\alpha_\omega(\alpha)\frac{P}{\beta^* k\tau}
  + \bar{\rho}\,D_{k\omega}
  - \bar{\rho}\,\beta_\omega\,\omega_0^2 \nonumber\\
  &\quad + \frac{\partial}{\partial x_k}\!\left[\left(\bar{\mu}\delta_{kl} + \bar{\rho}\frac{C_\mu^{\mathrm{EB}}}{\sigma_\omega}\tau \tilde{R}_{kl}\right)\frac{\partial \omega_0}{\partial x_l}\right],
\end{align}
where
\begin{equation}\label{eq:blended_coeff}
\begin{aligned}
  \alpha_\omega(\alpha) &= (1 - \alpha^3)\,\alpha_{\omega,1} + \alpha^3\,\alpha_{\omega,2}, \\
  D_{k\omega} &= \alpha^3\,\frac{C_{cd}\,C_\mu^{\mathrm{EB}}}{\sigma_\omega}\,\frac{\tau}{k}\max\!\left(\frac{\partial k}{\partial x_k}\tilde{R}_{kl}\frac{\partial \omega_0}{\partial x_l},\; 0\right).
\end{aligned}
\end{equation}
As in \citet{durbin2026omega}, where the eddy-viscosity production $2C_{\omega 1}|S|^2 = C_{\omega 1}(P/k)\omega$ uses the reconstructed $\omega$ while destruction uses $-C_{\omega 2}\omega_0^2$, production in (\ref{eq:omega0_eqn}) employs the physical time scale $\tau$ and destruction employs $-\bar{\rho}\beta_\omega\omega_0^2$. Where $\tau = k/\varepsilon$, production reduces to $\bar{\rho}\alpha_\omega(\alpha)(P/k)\omega$, sustaining buffer-layer scale generation where $\omega_0 \ll \omega$, while $-\bar{\rho}\beta_\omega\omega_0^2$ remains regular as $\omega_0 \to 0$. At the wall, the Kolmogorov bound $\tau|_w = C_T\sqrt{\nu/\varepsilon_w}$ ensures that $P/(\beta^* k\tau)$ vanishes as $O(y^2)$ in parallel shear flows and at least as $O(y)$ in spatially developing boundary layers; in low-$\Rey_t$ free streams where $\Rey_t \equiv k^2/(\nu\varepsilon) < C_T^2$, it caps scale production while leaving $-\bar{\rho}\beta_\omega\omega_0^2$ independent of $\tau$, preserving power-law turbulence decay (\S\,\ref{sec:comp}). Clipping $D_{k\omega} \ge 0$ limits free-stream sensitivity at turbulent edges \citep{wilcox2008}.

\subsection{Boundary conditions and model constants}\label{sec:bc_and_comp}

All turbulence variables, namely the six Reynolds stresses, $\omega_0$ and the elliptic blending variable $\alpha$, satisfy homogeneous Dirichlet conditions at smooth no-slip walls:
\begin{equation}\label{eq:wall_bc}
  \tilde{R}_{ij}|_w = 0, \qquad \omega_0|_w = 0, \qquad \alpha|_w = 0.
\end{equation}

The complete set of model constants is
\begin{gather}
  g_1 = 3.4,\; g_1^* = 1.80,\; g_3 = 0.8,\; g_3^* = 1.30,\; g_4 = 1.25,\; g_5 = 0.40, \label{eq:const_ssg}\\
  C_\mu^{\mathrm{EB}} = 0.21,\; \sigma_k = 1.0,\; \sigma_\omega = 1.15,\; C_T = 6.0,\; C_L = 0.133,\; C_\eta = 80.0, \label{eq:const_eb}\\
  \beta^* = 0.09,\; \alpha_{\omega,1} = \tfrac{5}{9},\; \alpha_{\omega,2} = 0.44,\; \beta_\omega = 0.0747,\; C_{cd} = 2.0,\; A = 0.02. \label{eq:const_w0}
\end{gather}
The constants (\ref{eq:const_ssg})--(\ref{eq:const_eb}) are unchanged from the quasi-linear SSG closure and $\varepsilon$-EBRSM. In (\ref{eq:const_w0}), $\alpha_{\omega,2}$, $\beta_\omega$ and $C_{cd}$ follow from the outer transformation above, and $\beta^* = 0.09$ sets the $\omega$ scaling convention since the closed equations depend only on $A/\beta^*$ and $\beta_\omega/\beta^*$. Reusing the cubic blending weight $\alpha^3$ from (\ref{eq:blend}) and adopting the standard inner production coefficient $\alpha_{\omega,1} = 5/9$ \citep{wilcox1988}, equivalent to fixing $P/\varepsilon \approx 1.23$ in Manceau's $A_1$ factor (\S\,\ref{sec:edge}), replace the quadratic $A_1$ source of $\varepsilon$-EBRSM. Within this fixed structure, $A = 0.02$ is the sole newly calibrated constant, fitted to plane channel flow at $\Rey_\tau = 395$ (\S\,\ref{sec:disc_calib}). The set (\ref{eq:const_ssg})--(\ref{eq:const_w0}) is fixed across all cases below; the compressible turbulent heat-flux closure is given in \S\,\ref{sec:comp}.

\subsection{Numerical implementation}\label{sec:numerics}

One-dimensional channel flows (\S\,\ref{sec:chan_results}--\ref{sec:rotchan}) are computed with an in-house one-dimensional cell-centred finite-volume code; in \S\,\ref{sec:disc_conv}, the same discretization is run with segregated Picard sweeps to test iterative stability. Two- and three-dimensional incompressible flows (\S\,\ref{sec:zpg} and \S\,\ref{sec:incomp}) are solved with the steady SIMPLE finite-volume solver in OpenFOAM using second-order linear-upwind convection and second-order central diffusion. Compressible boundary layers (\S\,\ref{sec:comp}) use the implicit density-based solver HiSA \citep{heyns2014} with $\mathrm{AUSM}^+$-up convective fluxes \citep{liou2006}.

On identical grids, $\omega_0$-EBRSM is compared with the \citet{manceau2015} $\varepsilon$-EBRSM (\ref{eq:R_eqn})--(\ref{eq:eps_ebrsm}) and with SSG/LRR-$\omega$; throughout this paper, $y_1$ and $y_1^+$ denote the distance from the wall to the wall-adjacent cell centre. Across all three solvers, SSG/LRR-$\omega$ uses the generalized gradient diffusion ($D_{\mathrm{GD}}$) formulation of \citet{cecora2015} and \citet{eisfeld2016} with $C_2^{\mathrm{LRR}} = 0.52$, Daly--Harlow stress diffusion and Menter's $F_1$ blending function. In all three solvers, $\varepsilon$-EBRSM enforces the discrete first-cell viscous-sublayer limit $\varepsilon_1 = 2\nu k_1/y_1^2$ at the wall-adjacent cell centre \citep{gajetti2024}. SSG/LRR-$\omega$ prescribes the first cell centre at the analytical asymptote $\omega_1 = 6\nu/(\beta_1 y_1^2)$ with $\beta_1 = 0.075$, distinct from Menter's tenfold wall-face boundary value $\omega_w = 60\nu/(\beta_1 y_1^2)$ \citep{menter1994,eisfeld2016}; switching to the $60\nu/(\beta_1 y_1^2)$ condition is quantified in \S\,\ref{sec:disc_grid}. Unless noted otherwise, $\varepsilon$-EBRSM is solved without artificial diagonal stabilization, i.e.\ without adding a vanishing steady pseudo-relaxation term to the $\varepsilon$ equation; only the periodic-hill flow requires such diagonal damping to converge under second-order convection (\S\,\ref{sec:hills}).

\section{Asymptotic behaviour and scaling of the \texorpdfstring{$\omega_0$}{omega0} equation}\label{sec:theory}

\subsection{Near-wall asymptotics and \texorpdfstring{$k$--$\varepsilon$}{k-epsilon} decoupling}\label{sec:nearwall}

Near a smooth no-slip wall in parallel constant-property flow, the Helmholtz equation (\ref{eq:alpha_eqn}) gives $\alpha = O(y)$ as $y \to 0$. Because the wall model (\ref{eq:wall_phi_eps}) imposes a total sink of $6(\varepsilon/k)R_{12}$ on the shear stress, $R_{12} = O(y^4)$, so the production term $P/(\beta^* k\tau)$ in (\ref{eq:omega0_eqn}) vanishes as $O(y^2)$, matching $-\beta_\omega\omega_0^2 = O(y^2)$ while turbulent and cross-diffusion enter at higher order. Molecular diffusion therefore enforces $\mathrm{d}^2\omega_0/\mathrm{d}y^2|_w = \mathrm{d}^3\omega_0/\mathrm{d}y^3|_w = 0$. With $\omega_0|_w = 0$ and a finite wall slope $s_0 \equiv \mathrm{d}\omega_0/\mathrm{d}y|_w > 0$,
\begin{equation}\label{eq:w0_sublayer}
  \omega_0(y) = s_0 y + O(y^4),
  \qquad
  X = \frac{\omega_0 y^2}{\nu} = \frac{s_0}{\nu}\,y^3 + O(y^6),
\end{equation}
and the mapping (\ref{eq:mapping})--(\ref{eq:eps_def}) expands as
\begin{equation}\label{eq:eps_over_k_sublayer}
  \frac{\varepsilon}{k}
  = \beta^*\omega
  = \beta^*\omega_0 + \frac{2\nu}{y^2}\exp(-AX)
  = \frac{2\nu}{y^2} + (\beta^* - 2A)\,s_0 y + O(y^4).
\end{equation}
The leading correction to $2\nu/y^2$ enters three orders higher, at $O(y)$, and stays positive for $A < \beta^*/2$. Substituting (\ref{eq:eps_over_k_sublayer}) into the wall limit of the Reynolds-stress equations (\ref{eq:R_eqn}) and (\ref{eq:wall_phi_eps}) with the $y$-axis aligned along the wall normal yields
\begin{equation}\label{eq:euler_cauchy}
  \nu\frac{\mathrm{d}^2 R_{11}}{\mathrm{d}y^2} = \frac{2\nu}{y^2} R_{11} + O(y^2),
  \qquad
  \nu\frac{\mathrm{d}^2 R_{22}}{\mathrm{d}y^2} = \frac{12\nu}{y^2} R_{22} + O(y^3),
\end{equation}
with the same tangential balance for $R_{33}$, while the remaining wall and outer pressure--strain terms enter at higher order. These Euler--Cauchy equations directly recover $R_{11}, R_{33} \sim y^2$ and $R_{22} \sim y^4$, yielding quadratic near-wall decay of $k$ and a finite, non-zero wall dissipation as required by the Kolmogorov bounds (\ref{eq:scales}).

Standard $\omega$-based closures behave differently near the wall. Because the $k$--$\omega$ asymptote $\omega \to 6\nu/(\beta_1 y^2)$ makes the wall dissipation rate $\varepsilon/k = 7.2\nu/y^2$ much larger than $2\nu/y^2$, it forces a steeper decay $k \sim y^{3.23}$ and a vanishing wall dissipation. In two-equation $k$--$\omega$ models without a Kolmogorov bound, this remains self-consistent because $k$ acts primarily as an auxiliary energy scale. In SSG/LRR-$\omega$, however, the same elevated rate acts directly on the Reynolds stresses and breaks the exact quadratic sublayer law: isotropic wall dissipation gives $R_{11} \sim y^{3.23}$ at the wall, while the LRR return-to-isotropy term drives the deviatoric stress $R_{ij} - \tfrac{2}{3}k\delta_{ij}$ to decay even faster as $y^{4.13}$, producing an apparent slope near $(y^+)^{3.7}$ across the sublayer-to-buffer transition (\S\,\ref{sec:zpg}). Without elliptic wall blocking and two-component dissipation, the buffer-layer $R_{11}$ peak is also strongly suppressed \citep{sporschill2022}.

In $\varepsilon$-EBRSM, the wall sinks in (\ref{eq:wall_phi_eps}) depend on the nonlinear ratio $\varepsilon/k$ of two coupled transported fields, and the discrete wall condition $\varepsilon_1 = 2\nu k_1/y_1^2$ ties the first-cell dissipation directly to $k_1$ with $O(y_1^{-2})$ gain. As in any $\omega$-based closure, setting $\varepsilon = \beta^* k\omega$ cancels $k$ identically from $\varepsilon/k$. In $\omega_0$-EBRSM, the mapping (\ref{eq:mapping}) pairs this cancellation with homogeneous wall conditions $\omega_0|_w = 0$ and the exact two-component sublayer damping rates, decoupling the wall scale condition from $k_1$ without losing the elliptic-blending sublayer balance.

\subsection{Equilibrium limits and non-equilibrium relation to the \texorpdfstring{$\varepsilon$}{epsilon} equation}\label{sec:edge}

Where $\tau = k/\varepsilon$, transforming the constant-density $\varepsilon$-EBRSM equation (\ref{eq:eps_ebrsm}) via $\varepsilon = \beta^* k\omega$ and the half-trace of (\ref{eq:R_eqn}) gives
\begin{align}\label{eq:omega_exact}
  \frac{\mathrm{D}\omega}{\mathrm{D}t}
  &= \left[\alpha_{\omega,2} + C_{\varepsilon 1} A_1 (1 - \alpha^3)\frac{P}{\varepsilon}\right]\frac{P}{\beta^* k\tau}
  - \beta_\omega \omega^2
  + \frac{\partial}{\partial x_k}\!\left(D_{kl}^{(\varepsilon)}\frac{\partial\omega}{\partial x_l}\right) \nonumber\\
  &\quad + \frac{2}{k}\,D_{kl}^{(\varepsilon)}\frac{\partial k}{\partial x_k}\frac{\partial\omega}{\partial x_l}
  + \frac{\omega}{k}\!\left(\frac{1}{\sigma_\varepsilon} - \frac{1}{\sigma_k}\right)\frac{\partial}{\partial x_k}\!\left(C_\mu^{\mathrm{EB}}\tau R_{kl}\frac{\partial k}{\partial x_l}\right),
\end{align}
with $D_{kl}^{(\varepsilon)} = \nu\delta_{kl} + (C_\mu^{\mathrm{EB}}/\sigma_\varepsilon)\tau R_{kl}$.

For $\alpha = 1$, $\Delta = 0$ and $\nabla k = 0$, (\ref{eq:omega0_eqn}) coincides identically with (\ref{eq:omega_exact}), which preserves the isotropic decay exponent $n = \beta^*/\beta_\omega = 1.205$ and homogeneous-shear equilibrium $(P/\varepsilon)_\infty = \beta_\omega/(\beta^*\alpha_{\omega,2}) = 1.886$. In the asymptotic logarithmic layer with $P = \varepsilon = u_\tau^3/(\kappa y)$, outer SSG equilibrium gives $c_\tau \equiv -R_{12}/k \approx 0.305$ and $c_{22} \equiv R_{22}/k \approx 0.407$; a balance between $(\beta_\omega - \beta^*\alpha_{\omega,2})\omega_0^2$ and wall-normal Daly--Harlow diffusion yields the same asymptotic von K\'arm\'an constant as $\varepsilon$-EBRSM,
\begin{equation}\label{eq:kappa_rsm}
  \kappa_{\mathrm{RSM}}
  = \sqrt{\frac{\sigma_\omega\,(\beta_\omega/\beta^* - \alpha_{\omega,2})\,c_\tau^3}{C_\mu^{\mathrm{EB}}\,c_{22}}}
  = \sqrt{\frac{\sigma_\omega\,(C_{\varepsilon 2} - C_{\varepsilon 1})\,c_\tau^3}{C_\mu^{\mathrm{EB}}\,c_{22}}}
  \approx 0.385,
\end{equation}
close to the high-Reynolds-number channel DNS value $\kappa = 0.384 \pm 0.004$ \citep{lee2015}.

Where $\alpha < 1$ or $\nabla k \neq 0$, (\ref{eq:omega0_eqn}) departs from (\ref{eq:omega_exact}) in its near-wall and non-equilibrium terms. Cubic-$\alpha$ blending of the linear production coefficient $\alpha_\omega(\alpha) = \alpha_{\omega,2} + (\alpha_{\omega,1} - \alpha_{\omega,2})(1 - \alpha^3)$, together with the mapping $\Delta$, replaces the quadratic factor $C_{\varepsilon 1} A_1(1 - \alpha^3)P/\varepsilon$, while bounded destruction $-\beta_\omega\omega_0^2$ replaces $-\beta_\omega\omega^2$. Equating the near-wall production coefficients in (\ref{eq:blended_coeff}) and (\ref{eq:omega_exact}) shows that fixing $\alpha_{\omega,1} = 5/9$ is algebraically equivalent to freezing the production-to-dissipation ratio inside Manceau's $A_1$ factor at $P/\varepsilon = (\alpha_{\omega,1} - \alpha_{\omega,2})/(C_{\varepsilon 1}A_1) \approx 1.23$. Wherever local $P/\varepsilon$ falls into $0 < P/\varepsilon < 1.23$ inside the wall layer, $\omega_0$-EBRSM therefore generates stronger scale production than $\varepsilon$-EBRSM, a contributing factor in the low-rotation cyclonic response of \S\,\ref{sec:rotchan}. Turbulent cross-diffusion is weighted by $\alpha^3$ and clipped to $\max(\cdot, 0)$, suppressing negative cross-diffusion where $\nabla k$ and $\nabla\omega_0$ are opposed, and the molecular cross-diffusion and $(\sigma_\varepsilon^{-1} - \sigma_k^{-1}) = -0.130$ $k$-diffusion remainder in (\ref{eq:omega_exact}) are omitted.

To clarify what turbulent/non-turbulent edge constraints actually require of the omitted $k$-diffusion remainder, we apply the one-dimensional propagating-front analysis of \citet{cazalbou1994} and \citet{kok2000} at distance $\xi = ct - y > 0$ inside the turbulent region, where $k \propto \xi^p$, $\omega \propto \xi^q$ and the outer diffusivity scales as $k/\omega \propto \xi^{p-q}$ with $p - q = 1$. Writing $\sigma_k^* \equiv \sigma_k^{-1} = 1.0$, $\sigma_\omega^* \equiv \sigma_\omega^{-1} \approx 0.870$ and $\sigma_d \equiv C_{cd}/\sigma_\omega \approx 1.739$, the exact transformed $\varepsilon$-EBRSM equation (\ref{eq:omega_exact}), retaining the remainder, yields the \citet{cazalbou1994} $k$--$\varepsilon$ front exponents
\begin{equation}\label{eq:tnt_eps}
  p_\varepsilon = \frac{\sigma_\omega^*}{2\sigma_\omega^* - \sigma_k^*} \approx 1.176,
  \qquad
  q_\varepsilon = \frac{\sigma_k^* - \sigma_\omega^*}{2\sigma_\omega^* - \sigma_k^*} \approx 0.176,
\end{equation}
so that $\varepsilon \propto \xi^{1.353}$. Along this analytical front, the remainder scales as $\xi^{q_\varepsilon - 1}$, the same order as advection and diffusion rather than a stronger analytical singularity, and both $k$ and $\omega$ vanish smoothly with positive front speed $c > 0$. Without the remainder, the \citet{kok2000} front solution gives
\begin{equation}\label{eq:tnt_kok}
  p_\omega = \frac{\sigma_\omega^*}{\sigma_\omega^* - \sigma_k^* + \sigma_d},
  \qquad
  q_\omega = \frac{\sigma_k^* - \sigma_d}{\sigma_\omega^* - \sigma_k^* + \sigma_d},
\end{equation}
which requires $\sigma_\omega^* - \sigma_k^* + \sigma_d > 0$ for positive front speed $c > 0$ and weak free-stream dependence, and $\sigma_k^* - \sigma_d > 0$ for a strictly valid weak solution with $\omega \to 0$ and finite velocity gradient at the edge. With the present outer coefficients inherited from (\ref{eq:omega_exact}), $\sigma_\omega^* - \sigma_k^* + \sigma_d = 1.609 > 0$ holds whereas $\sigma_k^* - \sigma_d = -0.739 < 0$, placing (\ref{eq:omega0_eqn}) in the same regime as the outer branch of \citet{menter1994}, as shown by \citet{kok2000}: unclipped cross-diffusion gives $q_\omega = -0.46 < 0$, while positive clipping $\max(\cdot, 0)$ suppresses negative cross-diffusion and collapses the edge to $k \propto \xi$ with $\omega$ approaching a finite edge value smoothly from below as $\omega_e - O(\xi^{\sigma_\omega/\sigma_k})$. Omitting the remainder is therefore a discrete-solver simplification rather than an analytical necessity, avoiding the indefinite, non-conservative second-derivative quotient $(\omega/k)\,\partial(C_\mu^{\mathrm{EB}}\tau R_{kl}\partial k/\partial x_l)/\partial x_k$ near low-$k$ edges and kinetic-energy extrema. Principled treatments exist: setting $\sigma_k = \sigma_\omega = 1.15$ eliminates the remainder identically while preserving $\kappa_{\mathrm{RSM}}$, or reducing $C_{cd}$ into the \citet{kok2000} window $(\sigma_\omega - \sigma_k)/\sigma_k < C_{cd} < \sigma_\omega/\sigma_k$, namely $0.15 < C_{cd} < 1.15$, restores a valid $\omega \to 0$ front. Here we keep Manceau's stress-equation diffusivity $\sigma_k = 1.0$ and standard $C_{cd} = 2.0$ so that the stress equations remain unaltered; the resulting non-equilibrium shifts vanish in equilibrium attached flows and are evaluated candidly as a two-sided structural consequence of the Menter-type outer $\omega$ equation in \S\,\ref{sec:incomp} and \S\,\ref{sec:disc_noneq}.

\subsection{Semi-local scaling in variable-property boundary layers}\label{sec:semilocal}

In the constant-stress inner layer of a compressible boundary layer, we introduce the semi-local variables \citep{huang1995}
\[
  y^* = \frac{y\sqrt{\bar{\rho}\tau_w}}{\bar{\mu}},
  \quad
  \hat{k}^* = \frac{\bar{\rho}k}{\tau_w},
  \quad
  \hat{\varepsilon}^* = \frac{\bar{\rho}\bar{\mu}\varepsilon}{\tau_w^2},
  \quad
  \hat{\omega}^* = \frac{\bar{\mu}\omega}{\tau_w},
  \quad
  \hat{\omega}_0^* = \frac{\bar{\mu}\omega_0}{\tau_w}.
\]
With local kinematic viscosity $\nu = \bar{\mu}/\bar{\rho}$, the wall mapping (\ref{eq:mapping}) is exactly semi-locally invariant:
\begin{equation}\label{eq:mapping_ystar}
  X = \frac{\omega_0 y^2}{\nu} \equiv \hat{\omega}_0^*(y^*)^2,
  \qquad
  \hat{\omega}^* = \hat{\omega}_0^* + \frac{2}{\beta^*(y^*)^2}\exp\!\left(-A\,\hat{\omega}_0^*(y^*)^2\right).
\end{equation}
No wall-reference parameters enter (\ref{eq:mapping_ystar}) \citep{durbin2026omega}, and the sublayer identity $\hat{\varepsilon}^* \to 2\hat{k}^*/(y^*)^2$ holds automatically across property variations.

At a smooth no-slip wall, $\omega_0|_w = 0$, the Kolmogorov bound (\ref{eq:scales}) keeps $\tau$ finite, and the production ratio $P/k$ vanishes as $y \to 0$; all source, advection and turbulent-diffusion terms in (\ref{eq:omega0_eqn}) therefore vanish at the wall, reducing the wall-normal balance to
\begin{equation}\label{eq:wall_flux_w0}
  \left.\frac{\mathrm{d}}{\mathrm{d}y}\!\left(\bar{\mu}\frac{\mathrm{d}\omega_0}{\mathrm{d}y}\right)\right|_w = 0,
  \qquad
  \bar{\mu}(y)\,\frac{\mathrm{d}\omega_0}{\mathrm{d}y} = \bar{\mu}_w \left.\frac{\mathrm{d}\omega_0}{\mathrm{d}y}\right|_w + O(y^2).
\end{equation}
The wall-flux balance (\ref{eq:wall_flux_w0}) involves only $\bar{\mu}(y)$ and keeps $\omega_0|_w = 0$ well-posed under variable properties \citep{durbin2026omega}. Away from $y = 0$, writing $g_\rho \equiv \mathrm{d}\ln\bar{\rho}/\mathrm{d}\ln y$, $g_\mu \equiv \mathrm{d}\ln\bar{\mu}/\mathrm{d}\ln y$ and $\mathcal{J} \equiv 1 + \tfrac{1}{2}g_\rho - g_\mu$, so that $\mathrm{d}y^*/\mathrm{d}y = (y^*/y)\mathcal{J}$, gives the molecular fluxes
\begin{subequations}\label{eq:semilocal_mol_flux}
\begin{align}
  \bar{\mu}\frac{\mathrm{d}\omega_0}{\mathrm{d}y} &= \frac{\tau_w}{y}\!\left(\mathcal{J}\,y^*\frac{\mathrm{d}\hat{\omega}_0^*}{\mathrm{d}y^*} - g_\mu\hat{\omega}_0^*\right), \label{eq:mol_w0}\\
  \bar{\mu}\frac{\mathrm{d}k}{\mathrm{d}y} &= \frac{\bar{\mu}\tau_w}{\bar{\rho}y}\!\left(\mathcal{J}\,y^*\frac{\mathrm{d}\hat{k}^*}{\mathrm{d}y^*} - g_\rho\hat{k}^*\right), \label{eq:mol_k}\\
  \bar{\mu}\frac{\mathrm{d}\varepsilon}{\mathrm{d}y} &= \frac{\tau_w^2}{\bar{\rho}y}\!\left(\mathcal{J}\,y^*\frac{\mathrm{d}\hat{\varepsilon}^*}{\mathrm{d}y^*} - (g_\rho + g_\mu)\hat{\varepsilon}^*\right). \label{eq:mol_eps}
\end{align}
\end{subequations}
Below the temperature peak on a strongly cooled wall, at $y^* \lesssim 10$ where $g_\rho < 0$, $g_\mu > 0$ and $\mathcal{J} < 1$, the molecular fluxes (\ref{eq:semilocal_mol_flux}) depart from their constant-property semi-local forms. The key distinction between the two elliptic-blending closures in this layer is whether $\hat{\omega}^* = \hat{\varepsilon}^*/(\beta^*\hat{k}^*)$ is constrained algebraically. In $\omega_0$-EBRSM, the mapping (\ref{eq:mapping_ystar}) dominates across $y^* \lesssim 8$ and locks $\hat{\omega}^*$ in semi-local coordinates despite the property terms in (\ref{eq:mol_w0}), while $\alpha^3 \ll 1$ suppresses inner cross-diffusion; in the computed boundary layers of \S\,\ref{sec:comp}, $(\varepsilon/k)/(2\nu/y^2)$ remains invariant at $1.04$ at $y^* = 3$ and $1.16$--$1.17$ at $y^* = 5$ across M2p5, M6Tw025 and M14Tw018, matching the incompressible channel profile. In $\varepsilon$-EBRSM, $\varepsilon$ is transported independently via (\ref{eq:mol_eps}) subject only to the first-cell condition $\varepsilon_1 = 2\nu k_1/y_1^2$; even without wall cooling, $(\varepsilon/k)/(2\nu/y^2)$ dips below unity to $0.63$--$0.67$ at $y^* = 3$ and $0.74$--$0.76$ at $y^* = 5$ in incompressible channel flow and adiabatic M2p5. Under strong wall cooling at M6Tw025 and M14Tw018, property variations in (\ref{eq:mol_k})--(\ref{eq:mol_eps}) produce an additional downward shift of roughly $20\%$ across $y^* = 3$--$5$, lowering $(\varepsilon/k)/(2\nu/y^2)$ to $0.48$--$0.50$ at $y^* = 3$ and $0.59$--$0.61$ at $y^* = 5$, which accompanies the buffer-layer velocity sag and upward skin-friction drift documented in \S\,\ref{sec:comp}.

In singular $k$--$\omega$ closures, the wall asymptote $\omega = 6\nu/(\beta_1 y^2)$ itself must be sustained by the sublayer balance $\mathrm{d}(\bar{\mu}\,\mathrm{d}\omega/\mathrm{d}y)/\mathrm{d}y = \bar{\rho}\beta_1\omega^2$. Under local property variations, that diffusion-to-destruction ratio scales as $(2 - g_\mu + g_\rho)(3 - 2g_\mu + g_\rho)/6$, which drops to roughly $0.69$--$0.75$ across $y^* = 2$--$5$ at M6Tw025 and M14Tw018 where $g_\rho < 0$ and $g_\mu > 0$, depressing $\omega$ and raising skin friction.

Farther from the wall in the outer logarithmic layer, at $y^* \gtrsim 30$ where $\alpha \approx 1$, $\Delta \approx 0$ and turbulent diffusion dominates, $\bar{\rho}k/\tau_w \approx \mathrm{const}$, $\varepsilon \propto \bar{\rho}^{-3/2}y^{-1}$ and $\omega_0 \propto \bar{\rho}^{-1/2}y^{-1}$. Standard Favre-averaged turbulent diffusion then departs from the constant-density balance at $O(g_\rho)$ \citep{huang1995,catris2000,hasan2025}. Across adiabatic supersonic walls and outside a cooled-wall temperature peak, density rises outward with $g_\rho > 0$, so both $\mathrm{d}k/\mathrm{d}y$ and $\mathrm{d}\omega_0/\mathrm{d}y$ are negative and $D_{k\omega} > 0$ is active; relative to the constant-density limit, the net outer turbulent scale-diffusion terms evaluate to
\begin{equation}\label{eq:varrho_diff}
  \mathcal{F}_\varepsilon = 1 + \tfrac{5}{2}g_\rho + O(g_\rho^2),
  \qquad
  \mathcal{F}_{\omega_0}^{\mathrm{tot}} = 1 + \tfrac{5}{2}g_\rho + O(g_\rho^2),
\end{equation}
for transformed $\varepsilon$-EBRSM in $\omega$-form and for $\omega_0$-EBRSM including active $D_{k\omega}$, respectively, where we truncate at $O(g_\rho)$ because turbulent $k$-diffusion also perturbs $P/\varepsilon$ from unity at $O(g_\rho^2)$. Because the two agree at leading order, both elliptic-blending closures and the $F_1 \to 0$ branch of SSG/LRR-$\omega$ share the classical outer reduction $\kappa_{\mathrm{eff}} \approx \kappa_{\mathrm{RSM}}(1 + \tfrac{5}{2}g_\rho)^{-1/2}$ on adiabatic supersonic walls (\S\,\ref{sec:comp}), whereas their divergence under strong cooling originates in the inner layer described above.

\section{Canonical wall-bounded flows}\label{sec:channel}

\subsection{Plane channel flow}\label{sec:chan_results}

\begin{figure}
  \centerline{\includegraphics[width=\textwidth]{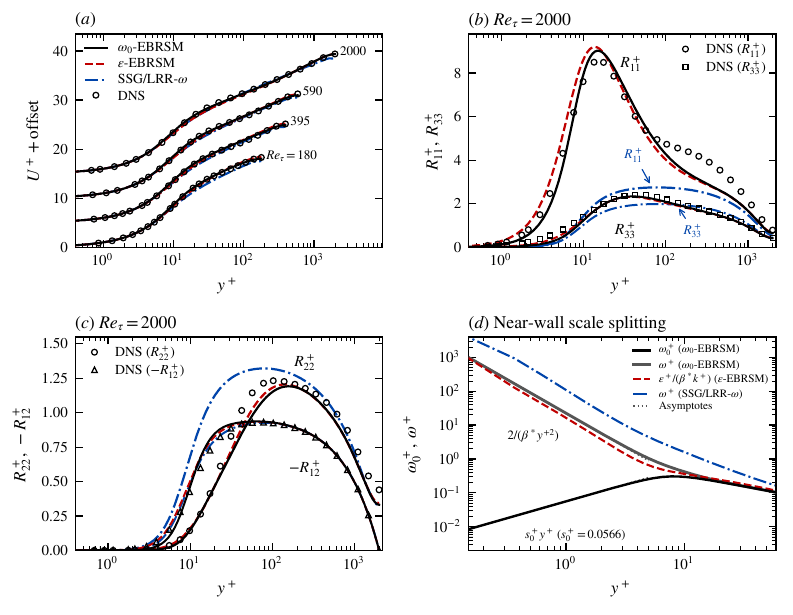}}
  \caption{Plane channel flow comparison against DNS \citep{moser1999,lee2015}: (\textit{a})~mean velocity profiles $U^+(y^+)$ across $\Rey_\tau = 180$--$2000$, shifted vertically by $0, 5, 10$ and $15$ units; (\textit{b})~streamwise ($R_{11}^+$, circles) and spanwise ($R_{33}^+$, squares) normal stresses at $\Rey_\tau = 2000$; (\textit{c})~wall-normal ($R_{22}^+$, circles) and shear ($-R_{12}^+$, triangles) stresses at $\Rey_\tau = 2000$; (\textit{d})~near-wall behaviour of transported $\omega_0^+$ (wall slope $s_0^+ = 0.0566$) and reconstructed $\omega^+$ in $\omega_0$-EBRSM compared with $\varepsilon^+/(\beta^* k^+)$ in $\varepsilon$-EBRSM and $\omega^+$ in SSG/LRR-$\omega$ at $\Rey_\tau = 2000$, together with their analytical asymptotes.}
  \label{fig:channel}
\end{figure}

Fully developed plane channel flow is computed with the one-dimensional finite-volume solver at the DNS friction Reynolds numbers $\Rey_\tau = 178.1, 392.2, 587.2$ \citep{moser1999} and $\Rey_\tau = 1994.8$ \citep{lee2015}, denoted nominally by $\Rey_\tau = 180, 395, 590$ and $2000$. All three closures share the same stretched grids of $400$ cells per half-channel with first cell-centre height $y_1^+ = 0.12$; near-wall grid convergence and segregated stability are assessed next in \S\,\ref{sec:disc_grid}. Table~\ref{tab:channel} lists the skin-friction coefficient $C_f = 2\tau_w/(\rho U_b^2)$, centreline velocity $U_c^+$ and peak normal stresses $R_{11,\max}^+$ and $R_{22,\max}^+$; the profiles are compared in figure~\ref{fig:channel}.

\suppressfloats[t]
\begin{table}
  \begin{center}
  \def~{\hphantom{0}}
  \begin{tabular}{llcccc}
    $\Rey_\tau$ & Model & $C_f\times 10^3$ & $U_c^+$ & $R_{11,\max}^+$ & $R_{22,\max}^+$ \\[3pt]
    $180$  & DNS \citep{moser1999} & $8.14$ & $18.30$ & $7.07$ & $0.70$ \\
           & $\omega_0$-EBRSM      & $8.12$ & $18.05$ & $7.78$ & $0.67$ \\
           & $\varepsilon$-EBRSM   & $7.98$ & $18.41$ & $8.02$ & $0.68$ \\
           & SSG/LRR-$\omega$      & $8.80$ & $17.55$ & $2.13$ & $1.01$ \\[4pt]
    $395$  & DNS \citep{moser1999} & $6.50$ & $20.13$ & $7.50$ & $0.99$ \\
           & $\omega_0$-EBRSM      & $6.45$ & $19.91$ & $8.50$ & $0.93$ \\
           & $\varepsilon$-EBRSM   & $6.34$ & $20.20$ & $8.76$ & $0.94$ \\
           & SSG/LRR-$\omega$      & $6.69$ & $19.53$ & $2.43$ & $1.16$ \\[4pt]
    $590$  & DNS \citep{moser1999} & $5.75$ & $21.26$ & $7.69$ & $1.08$ \\
           & $\omega_0$-EBRSM      & $5.77$ & $20.99$ & $8.71$ & $1.01$ \\
           & $\varepsilon$-EBRSM   & $5.70$ & $21.19$ & $8.95$ & $1.03$ \\
           & SSG/LRR-$\omega$      & $5.93$ & $20.52$ & $2.54$ & $1.22$ \\[4pt]
    $2000$ & DNS \citep{lee2015}   & $4.21$ & $24.40$ & $8.58$ & $1.23$ \\
           & $\omega_0$-EBRSM      & $4.19$ & $24.37$ & $9.02$ & $1.19$ \\
           & $\varepsilon$-EBRSM   & $4.19$ & $24.39$ & $9.20$ & $1.20$ \\
           & SSG/LRR-$\omega$      & $4.34$ & $23.50$ & $2.75$ & $1.32$ \\
  \end{tabular}
  \caption{Skin-friction coefficient, centreline velocity and peak normal stresses in plane channel flow across $\Rey_\tau = 180$--$2000$ from the one-dimensional finite-volume solver ($400$ cells per half-channel, $y_1^+ = 0.12$).}
  \label{tab:channel}
  \end{center}
\end{table}

Figure~\ref{fig:channel}(\textit{a}) shows that the mean velocity profiles of $\omega_0$-EBRSM and $\varepsilon$-EBRSM agree closely with DNS across all four Reynolds numbers. The logarithmic slope approaches the asymptotic value $\kappa_{\mathrm{RSM}} = 0.385$ from (\ref{eq:kappa_rsm}). Without low-Reynolds-number damping in the stress equations, $\omega_0$-EBRSM remains self-sustaining at $\Rey_\tau = 180$ and matches the DNS skin friction within $1\%$ across all four Reynolds numbers, closely tracking $\varepsilon$-EBRSM while avoiding the larger low-Reynolds-number over-prediction of SSG/LRR-$\omega$ (table~\ref{tab:channel}).

Reynolds stresses at $\Rey_\tau = 2000$ are compared in figure~\ref{fig:channel}(\textit{b},\textit{c}). Consistent with the sublayer asymptotics (\ref{eq:euler_cauchy}), both elliptic-blending models capture the near-wall peak of $R_{11}^+$ near $y^+ \approx 15$ and the wall-blocking suppression of $R_{22}^+$ for $y^+ < 40$; both mildly under-predict $R_{11}^+$ over the outer logarithmic region $y^+ \approx 100$--$1000$, a known feature of the shared outer SSG pressure--strain closure \citep{manceau2015}. Across table~\ref{tab:channel}, $\omega_0$-EBRSM slightly reduces the buffer-layer $R_{11,\max}^+$ overshoot of $\varepsilon$-EBRSM. SSG/LRR-$\omega$ instead under-predicts the buffer-layer peak of $R_{11}^+$ by roughly a factor of three and over-predicts $R_{22}^+$ near the wall \citep{sporschill2022}.

Near-wall scale splitting at $\Rey_\tau = 2000$ is shown in figure~\ref{fig:channel}(\textit{d}). In agreement with (\ref{eq:w0_sublayer}) and (\ref{eq:eps_over_k_sublayer}), the transported variable $\omega_0^+$ vanishes linearly as $s_0^+ y^+$ with dimensionless wall slope $s_0^+ = \nu^2 s_0 / u_\tau^3 = 0.0566$, and the reconstructed $\omega^+$ follows the sublayer asymptote $2/(\beta^* y^{+2})$ before merging with $\omega_0^+$ beyond $y^+ \approx 15$, closely tracking $\varepsilon^+/(\beta^* k^+)$ of $\varepsilon$-EBRSM across the sublayer and logarithmic layer. For comparison, the transported $\omega^+$ of SSG/LRR-$\omega$ diverges as $6/(\beta_1 y^{+2})$, which is a factor of $3.6$ larger near the wall.

\subsection{Near-wall grid independence and segregated stability}\label{sec:disc_grid}\label{sec:disc_conv}

\begin{figure}
  \centerline{\includegraphics[width=\textwidth]{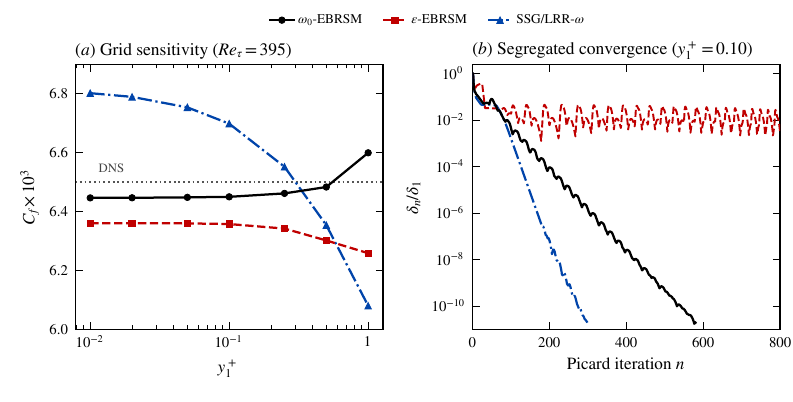}}
  \caption{Near-wall grid sensitivity and segregated stability in plane channel flow at $\Rey_\tau = 395$ from the one-dimensional finite-volume solver: (\textit{a})~skin-friction coefficient $C_f\times 10^3$ over $y_1^+ \in [0.01, 1.0]$ compared with DNS \citep{moser1999}; (\textit{b})~normalized maximum relative iterate update $\delta_n/\delta_1$ versus segregated Picard iteration $n$ from uniform initialization at $y_1^+ = 0.10$.}
  \label{fig:chan_tests}
\end{figure}

The near-wall $k$--$\varepsilon$ decoupling of \S\,\ref{sec:nearwall} is tested directly in the one-dimensional finite-volume solver at $\Rey_\tau = 395$ and $590$ on identical grids spanning $y_1^+ \in [0.01, 1.0]$ with fixed outer spacing $\Delta y/h = 0.02$. Figure~\ref{fig:chan_tests}(\textit{a}) compares $C_f \times 10^3$ at $\Rey_\tau = 395$ against DNS \citep{moser1999}. Both elliptic-blending closures establish a grid-independent plateau with variation below $0.1\%$ for $y_1^+ \le 0.10$ and drift by only about $2\%$ even at $y_1^+ = 1.0$. Governed by its singular wall asymptote, SSG/LRR-$\omega$ remains sensitive to the wall-adjacent spacing across the entire range, drifting by more than $10\%$ between $y_1^+ = 0.01$ and $1.0$. Its wall friction also shifts by about $2\%$ when the wall condition is increased tenfold to Menter's $60\nu/(\beta_1 y_1^2)$ \citep{menter1994,eisfeld2016}. The same grid-convergence trends hold at $\Rey_\tau = 590$.

Figure~\ref{fig:chan_tests}(\textit{b}) tracks the normalized maximum relative iterate update $\delta_n/\delta_1$, where $\delta_n = \max_\phi \|\phi^{(n)} - \phi^{(n-1)}\|_\infty / \|\phi^{(n)}\|_\infty$ over all transported fields $\phi$, during segregated Picard iteration from uniform initialization at $\Rey_\tau = 395$ and $y_1^+ = 0.10$ under identical under-relaxation ($\lambda_U = \lambda_\alpha = 0.5$, $\lambda_R = \lambda_{\mathrm{scale}} = 0.3$). Both SSG/LRR-$\omega$ and $\omega_0$-EBRSM converge exponentially below $10^{-10}$ at $y_1^+ = 0.10$, in roughly $300$ and $600$ sweeps respectively, and remain linearly stable down to $y_1^+ = 0.01$, although the segregated convergence rate of $\omega_0$-EBRSM slows markedly at $y_1^+ \le 0.02$. Without diagonal damping, $\varepsilon$-EBRSM converges for $y_1^+ \ge 0.50$, locks into persistent $O(10^{-2})$ oscillations at $y_1^+ = 0.10$, and loses linear Picard stability on finer grids ($y_1^+ \le 0.02$).

This segregated instability is driven by the explicit wall-coupling lag between $k_1$ and $\varepsilon_1 = 2\nu k_1/y_1^2$ under relaxation rather than representing an absolute barrier for $\varepsilon$-EBRSM: raising $\lambda_{\mathrm{scale}}$ to unity restores convergence at $y_1^+ = 0.10$. For this one-dimensional channel test, SSG/LRR-$\omega$ converges fastest at the cost of strong near-wall grid and wall-factor sensitivity, unmodified $\varepsilon$-EBRSM reaches a grid-independent plateau but becomes sensitive to relaxation on fine meshes, and $\omega_0$-EBRSM combines both the grid-independent plateau and fine-mesh segregated stability with homogeneous Dirichlet wall conditions; multi-dimensional solver convergence across all flows is summarized in \S\,\ref{sec:disc_num}.

\subsection{Spanwise-rotating channel flow}\label{sec:rotchan}

\begin{figure}
  \centerline{\includegraphics[width=\textwidth]{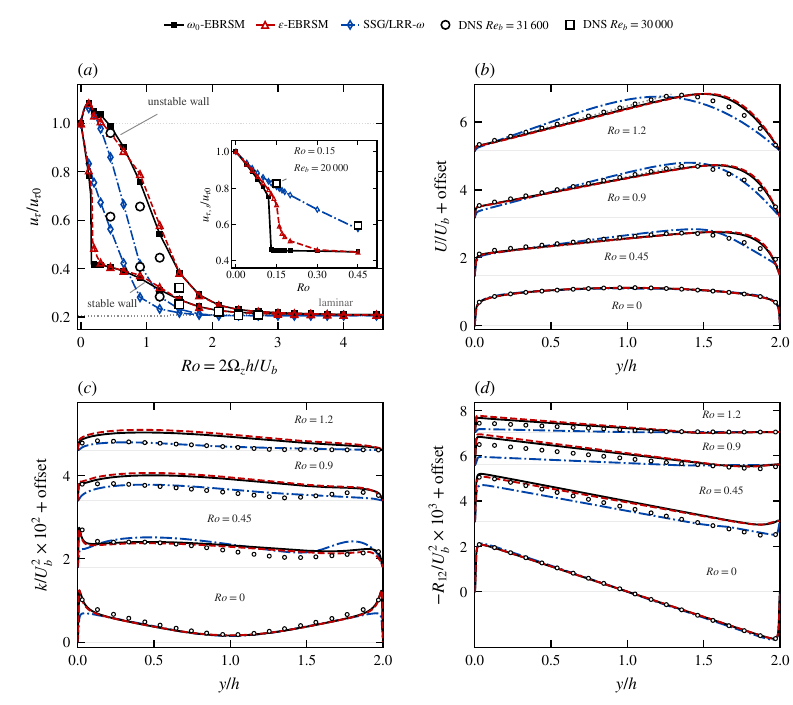}}
  \caption{Spanwise-rotating channel flow compared with the DNS of \citet{brethouwer2017}: (\textit{a})~normalized unstable-wall and stable-wall friction velocities $u_\tau/u_{\tau 0}$ versus $\mathit{Ro}$ at $\Rey_b = 31\,600$ for $\mathit{Ro} \le 1.2$ and $\Rey_b = 30\,000$ for $\mathit{Ro} \ge 1.5$, with symbols marking discrete computed cases joined by thin lines, dotted laminar Poiseuille limit, and an inset over $\mathit{Ro} \le 0.5$ showing the stable-wall transition at $\Rey_b = 20\,000$ with the $\mathit{Ro} = 0.15$ and $0.45$ DNS anchors; (\textit{b})~mean velocity $U/U_b$ at $\Rey_b = 31\,600$ and $\mathit{Ro} = 0, 0.45, 0.9$ and $1.2$, shifted vertically by $0, 1.47, 3.19$ and $5.15$, with dotted slopes $\mathrm{d}U/\mathrm{d}y = 2\Omega_z$; (\textit{c})~$k/U_b^2\times 10^2$, shifted by $0, 1.80, 3.40$ and $4.61$; (\textit{d})~$-R_{12}/U_b^2\times 10^3$, shifted by $0, 3.10, 5.60$ and $7.05$. Profiles in (\textit{b}--\textit{d}) span from the anti-cyclonic ($y = 0$) to the cyclonic ($y = 2h$) wall.}
  \label{fig:rotchan}
\end{figure}

To test whether the $\omega_0$ equation preserves the frame-rotation response of second-moment closures without rotation-specific constants, we compute fully developed channel flow rotating about the spanwise axis and compare against the direct numerical simulations of \citet{brethouwer2017} at $\Rey_b = U_b h/\nu = 31\,600$ for $\mathit{Ro} = 2\Omega_z h/U_b \le 1.2$ and $\Rey_b = 30\,000$ for $\mathit{Ro} \ge 1.5$, together with $\Rey_b = 20\,000$ for the low-rotation anchors at $\mathit{Ro} = 0.15$ and $0.45$; earlier fixed-$\Rey_\tau$ DNS and linear-stability analyses are given by \citet{grundestam2008}, \citet{wallin2013} and \citet{xia2016}. In the rotating frame, the exact Coriolis term enters (\ref{eq:R_eqn}) with zero trace so that $P$ is unchanged, and the rapid pressure--strain term (\ref{eq:ssg}) uses the objective absolute vorticity tensor:
\[
  P_{ij}^{\mathrm{rot}} = -2\Omega_k(\epsilon_{ikm}R_{jm} + \epsilon_{jkm}R_{im}),
  \qquad
  W_{ij}^{\mathrm{abs}} = W_{ij} - \epsilon_{ijk}\Omega_k,
\]
where $\Omega_k = \Omega_z\delta_{k3}$ is the frame rotation-rate vector and $\epsilon_{ijk}$ is the Levi-Civita tensor. To maintain frame objectivity in SSG/LRR-$\omega$, the inner LRR branch is written in the unified SSG tensor form and $W_{ij}^{\mathrm{abs}}$ is applied uniformly to the blended rapid pressure--strain tensor \citep{speziale1989,cecora2015}. Computations use the one-dimensional finite-volume solver on stretched grids of $N_y = 320$ cells with $y_1^+ \le 0.10$ at $\Rey_b = 31\,600$ and $30\,000$ and $N_y = 280$ at $\Rey_b = 20\,000$; refining from $N_y = 320$ to $480$ alters $u_\tau$ by less than $0.19\%$ at $\mathit{Ro} = 0$ and $0.45$ across all three closures. Figure~\ref{fig:rotchan} compares $\omega_0$-EBRSM, $\varepsilon$-EBRSM and SSG/LRR-$\omega$ with the DNS of \citet{brethouwer2017}.

Figure~\ref{fig:rotchan}(\textit{a}) shows that at $\mathit{Ro} = 0$, $\omega_0$-EBRSM at $\Rey_{\tau 0} = 1498$ and $\varepsilon$-EBRSM at $1500$ match the $\Rey_b = 31\,600$ DNS value of $1505$ within $0.5\%$, compared with $1523$ for SSG/LRR-$\omega$. On the unstable anti-cyclonic wall at $y = 0$, both elliptic-blending closures capture the low-rotation amplification peak of the friction velocity $u_{\tau,u}$ near $\mathit{Ro} \approx 0.12$ and the subsequent decay across the rotation sweep: at $\mathit{Ro} = 0.45$, $u_{\tau,u}/u_{\tau 0} = 0.988$ for $\omega_0$-EBRSM and $0.961$ for $\varepsilon$-EBRSM versus $0.960$ in DNS, remaining moderately above DNS over $\mathit{Ro} = 0.9$--$1.5$ before approaching the laminar branch. On the stable cyclonic wall at $y = 2h$, however, the friction velocity $u_{\tau,s}$ in both elliptic-blending closures undergoes an abrupt one-sided near-wall relaminarization rather than the gradual decay seen in DNS. At $\Rey_b = 20\,000$ (inset of figure~\ref{fig:rotchan}\textit{a}), where DNS decays smoothly to $u_{\tau,s}/u_{\tau 0} = 0.825$ at $\mathit{Ro} = 0.15$ and $0.594$ at $\mathit{Ro} = 0.45$, $\omega_0$-EBRSM collapses abruptly from $0.75$ to $0.46$ between $\mathit{Ro} = 0.12$ and $0.13$. In $\varepsilon$-EBRSM, the production-sensitive factor $A_1(1 - \alpha^3)P/\varepsilon$ relaxes as rotational stabilization lowers $P/\varepsilon$ below $1.23$ in the cyclonic buffer layer (\S\,\ref{sec:edge}), delaying the collapse to $\mathit{Ro} \approx 0.15$--$0.17$ and yielding $0.71$ at $\mathit{Ro} = 0.15$. The same ordering holds at $\Rey_b = 31\,600$, where upward and downward continuation in $\mathit{Ro}$ confirms a reproducible, non-hysteretic collapse near $\mathit{Ro} \approx 0.155$ in $\omega_0$-EBRSM and $\mathit{Ro} \approx 0.175$ in $\varepsilon$-EBRSM, leaving both closures at $0.41$ versus $0.61$ in DNS at $\mathit{Ro} = 0.45$.

At high rotation, absolute vorticity in laminar Poiseuille flow is single-signed everywhere for $\mathit{Ro} \ge 3.0$, where linear stability yields $\mathit{Ro}_c \to 3.0$ as $\Rey_b \to \infty$ \citep{wallin2013}, and the $\Rey_b = 30\,000$ DNS is nearly laminar by $\mathit{Ro} = 2.7$ with $\Rey_\tau = 301$ versus the laminar value of $300$. Both elliptic-blending closures nevertheless sustain weak residual turbulence past $\mathit{Ro} = 3$: at $\Rey_b = 30\,000$, $k_{\max}/U_b^2$ falls from $3.5\times 10^{-4}$ at $\mathit{Ro} = 3.0$ to $2.2\times 10^{-4}$ at $\mathit{Ro} = 3.5$ in $\omega_0$-EBRSM, and from $3.0\times 10^{-4}$ to $1.9\times 10^{-4}$ in $\varepsilon$-EBRSM, before complete relaminarization at $\mathit{Ro}_c \approx 4.08$ for $\omega_0$-EBRSM and $\mathit{Ro}_c \approx 3.89$ for $\varepsilon$-EBRSM. This delayed relaminarization stems primarily from the shared quasi-linear SSG pressure--strain closure (\ref{eq:ssg}), which remains unstable in homogeneous rotating shear up to $2\Omega_z/(\mathrm{d}U/\mathrm{d}y) \approx 1.07 > 1$; in the weak low-$\Rey_t$ tail, $\tau$-independent destruction $-\beta_\omega\omega_0^2$ shifts complete extinction slightly further in $\omega_0$-EBRSM than the Kolmogorov-bounded dissipation equation of $\varepsilon$-EBRSM.

SSG/LRR-$\omega$ tracks the gradual cyclonic decay at low rotation closely, giving $0.81$ versus $0.83$ at $\mathit{Ro} = 0.15$ and $\Rey_b = 20\,000$, but decays prematurely on the anti-cyclonic wall from $\mathit{Ro} = 0.45$ onward, dropping to $0.86$ versus $0.96$ in DNS and $0.28$ versus $0.45$ at $\mathit{Ro} = 1.2$, before relaminarizing completely by $\mathit{Ro}_c \approx 2.08$. This premature collapse follows directly from its near-wall anisotropy defect: the Coriolis shear-stress production $P_{12}^{\mathrm{rot}} = -2\Omega_z(R_{11} - R_{22})$ amplifies the anti-cyclonic shear stress $-R_{12}$ through the positive difference $R_{11} - R_{22}$, which SSG/LRR-$\omega$ suppresses by under-predicting $R_{11}$ and over-predicting $R_{22}$ near the wall (\S\,\ref{sec:nearwall} and \S\,\ref{sec:chan_results}). Both elliptic-blending closures preserve that near-wall anisotropy, capture the core zero-absolute-vorticity slope $\mathrm{d}U/\mathrm{d}y \approx 2\Omega_z$ across $\mathit{Ro} = 0.45$--$1.2$ (figure~\ref{fig:rotchan}\textit{b}), and reproduce the cross-channel asymmetry in $k$ and $-R_{12}$ while moderately over-predicting the anti-cyclonic levels at $\mathit{Ro} = 0.9$ and $1.2$ in line with their higher $u_{\tau,u}$ (figure~\ref{fig:rotchan}\textit{c},\textit{d}). By contrast, SSG/LRR-$\omega$ misses the near-wall kinetic-energy peaks at $\mathit{Ro} = 0$ and $0.45$, distorts the mean velocity away from the $2\Omega_z$ slope with a prematurely shifted maximum, and collapses $-R_{12}$ too early across $\mathit{Ro} = 0.45$--$1.2$.

\subsection{Zero-pressure-gradient boundary layer}\label{sec:zpg}

\begin{figure}
  \centerline{\includegraphics[width=\textwidth]{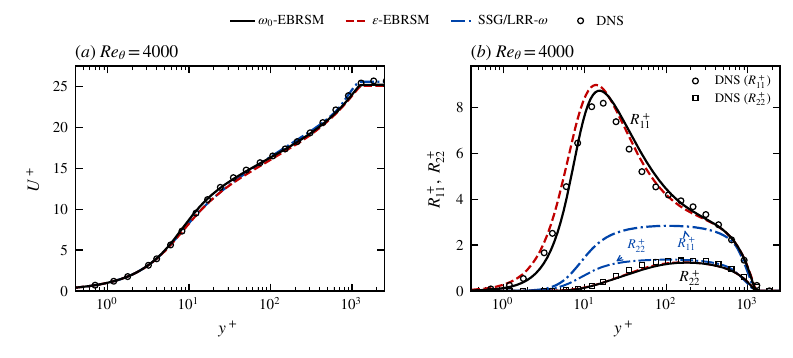}}
  \caption{Zero-pressure-gradient flat-plate boundary layer at $\Rey_\theta = 4000$ compared with the DNS of \citet{sillero2013}: (\textit{a})~mean velocity $U^+(y^+)$; (\textit{b})~streamwise ($R_{11}^+$, circles) and wall-normal ($R_{22}^+$, squares) normal stresses.}
  \label{fig:zpg}
\end{figure}

As the incompressible baseline for the spatially developing compressible boundary layers of \S\,\ref{sec:comp}, we compute a zero-pressure-gradient flat-plate boundary layer from a turbulent DNS inflow at momentum-thickness Reynolds number $\Rey_\theta = 677$ up to $\Rey_\theta = 4500$. Orthogonal grids of $240\times 160$ and $480\times 240$ cells with $y_1^+ < 0.1$ are used, and the predictions are compared with the DNS of \citet{schlatter2010} up to $\Rey_\theta = 3270$ and \citet{sillero2013} at $\Rey_\theta = 4000$. For $\omega_0$-EBRSM, refining the grid from $240\times 160$ to $480\times 240$ alters $C_f$ and the shape factor $H_{12} = \delta^*/\theta$ by less than $0.04\%$ across all stations. All three closures converge to steady solutions on the $240\times 160$ grid; figure~\ref{fig:zpg} compares the predictions at $\Rey_\theta = 4000$.

Over $\Rey_\theta = 2000$--$4000$, SSG/LRR-$\omega$ tracks the DNS skin friction and shape factor within $2\%$, whereas both elliptic-blending closures over-predict $C_f$ by roughly $3$--$5\%$ for $\omega_0$-EBRSM and $4$--$6\%$ for $\varepsilon$-EBRSM, with a correspondingly fuller outer profile and lower $H_{12}$. At $\Rey_\theta = 4000$ (figure~\ref{fig:zpg}\textit{a}), $\omega_0$-EBRSM and $\varepsilon$-EBRSM match the viscous sublayer and logarithmic layer closely; their elevated $C_f$ stems directly from a weaker outer wake above $y^+ \approx 300$, a known feature of the shared elliptic-blending SSG/GGDH closure \citep{manceau2015,sporschill2022}. In the inner layer (figure~\ref{fig:zpg}\textit{b}), consistent with \citet{sporschill2022}, SSG/LRR-$\omega$ distorts the inner-layer scaling to an apparent $R_{11}^+ \sim (y^+)^{3.7}$ across the sublayer-to-buffer transition (\S\,\ref{sec:nearwall}), yields a broad, depressed streamwise peak near $R_{11}^+ \approx 2.8$ around $y^+ \approx 100$, compared with about $8.2$ near $y^+ \approx 15$ in DNS, and over-predicts $R_{22}^+$ across the buffer layer. Both elliptic-blending models preserve the $(y^+)^2$ and $(y^+)^4$ viscous-sublayer trends, wall-blocking suppression of $R_{22}^+$ and the buffer-layer $R_{11}^+$ peak near $y^+ \approx 14$--$15$, with a mild overshoot to $8.7$--$9.0$. All three closures match the DNS peak Reynolds shear stress closely.

\FloatBarrier
\section{Secondary and separated flows}\label{sec:incomp}

We next evaluate $\omega_0$-EBRSM in four incompressible flows featuring corner-driven secondary motions or flow separation: a straight square duct, a backward-facing step, two-dimensional periodic hills and a three-dimensional asymmetric diffuser.

\subsection{Square duct flow}\label{sec:duct}

\begin{figure}
  \centerline{\includegraphics[width=\textwidth]{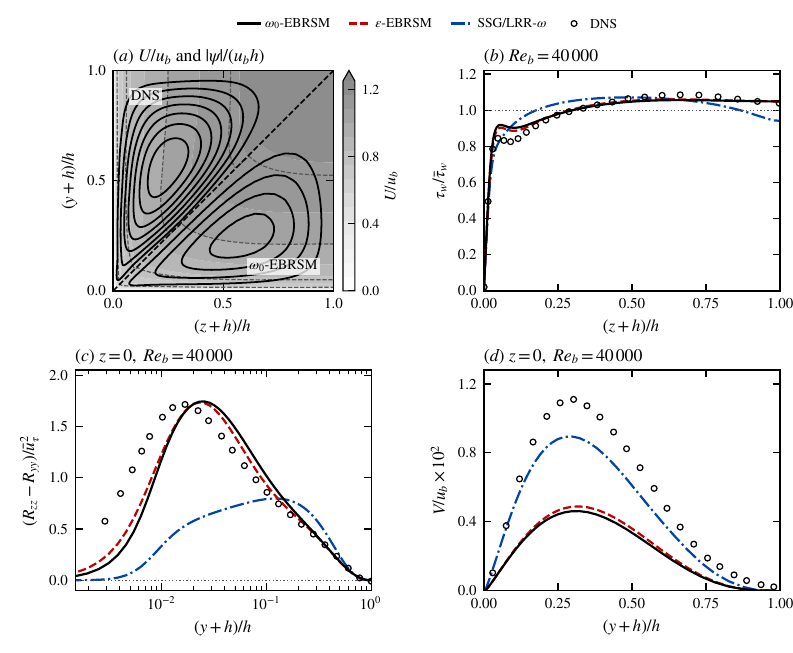}}
  \caption{Square-duct flow at $\Rey_b = 40\,000$ compared with the DNS of \citet{pirozzoli2018}, using coordinates centred on the duct axis so that $(y+h)/h$ and $(z+h)/h$ measure distance from the walls at $y = z = -h$: (\textit{a})~split-quadrant contours of streamwise velocity $U/u_b$ (shaded, dashed isovels at $0.6, 0.8, 1.0, 1.15$) and secondary-flow streamfunction $|\psi|/(u_b h)$ (solid lines, increment $2.5\times 10^{-4}$; DNS upper left, $\omega_0$-EBRSM lower right); (\textit{b})~wall shear stress $\tau_w/\bar{\tau}_w$ along the bottom wall; (\textit{c})~cross-plane normal-stress anisotropy $(R_{zz} - R_{yy})/\bar{u}_\tau^2$ and (\textit{d})~secondary velocity $V/u_b\times 10^2$ along the wall bisector $z = 0$.}
  \label{fig:duct}
\end{figure}

In a straight square duct with cross-section $(y, z) \in [-h, h]^2$ centred on the duct axis, Prandtl's secondary motions of the second kind are driven by cross-plane Reynolds-stress anisotropy, especially $R_{zz} - R_{yy}$ \citep{pirozzoli2018,modesti2018,eisfeld2016}. Following \citet{pirozzoli2018}, the bulk Reynolds number is defined on the duct width $2h$ as $\Rey_b = 2h u_b/\nu$, where $u_b$ is the bulk velocity, the Darcy friction factor is $f_D = 8(\bar{u}_\tau/u_b)^2$, and $\overline{\Rey}_\tau = \bar{u}_\tau h/\nu$ uses the perimeter-averaged friction velocity $\bar{u}_\tau = (\bar{\tau}_w/\rho)^{1/2}$. We compute this flow on orthogonal stretched meshes of $96^2$ cells at $\Rey_b = 4410$ and $17\,800$, $128^2$ at $\Rey_b = 40\,000$, all with $y_1^+ \le 0.20$, and a $160^2$ refinement with $y_1^+ = 0.09$ at $\Rey_b = 17\,800$. Predictions are compared with the DNS of \citet{pirozzoli2018} in table~\ref{tab:duct} and figure~\ref{fig:duct}.

\begin{table}
  \begin{center}
  \def~{\hphantom{0}}
  \setlength{\tabcolsep}{3pt}
  \begin{tabular}{llccccc}
    $\Rey_b$ & Model & $10^2 f_D$ & $\overline{\Rey}_\tau$ & $U_c/u_b$ & $10^2 V_{\mathrm{sec},\max}/u_b$ & $10^3|\psi|_{\max}/u_b h$ \\[3pt]
    $4410$   & DNS \citep{pirozzoli2018} & $3.65$ & $148.9$  & $1.324$ & $1.93$ & $2.37$ \\
             & $\omega_0$-EBRSM          & $3.93$ & $154.5$  & $1.287$ & $1.76$ & $2.03$ \\
             & $\varepsilon$-EBRSM$^\dagger$& $3.88$ & $153.5$  & $1.311$ & $1.73$ & $2.08$ \\
             & SSG/LRR-$\omega$$^\ddagger$ & $4.17$ & $159.2$  & $1.325$ & $2.84$ & $3.74$ \\[4pt]
    $17\,800$& DNS \citep{pirozzoli2018} & $2.68$ & $515.6$  & $1.270$ & $2.12$ & $2.04$ \\
             & $\omega_0$-EBRSM ($96^2$) & $2.67$ & $514.4$  & $1.228$ & $1.55$ & $1.10$ \\
             & $\omega_0$-EBRSM ($160^2$)& $2.67$ & $514.1$  & $1.228$ & $1.55$ & $1.10$ \\
             & $\varepsilon$-EBRSM       & $2.67$ & $514.5$  & $1.237$ & $1.54$ & $1.11$ \\
             & SSG/LRR-$\omega$          & $2.64$ & $510.8$  & $1.231$ & $1.47$ & $1.96$ \\[4pt]
    $40\,000$& DNS \citep{pirozzoli2018} & $2.20$ & $1048.5$ & $1.247$ & $2.12$ & $2.38$ \\
             & $\omega_0$-EBRSM          & $2.18$ & $1043.9$ & $1.215$ & $1.37$ & $1.15$ \\
             & $\varepsilon$-EBRSM       & $2.20$ & $1048.5$ & $1.221$ & $1.35$ & $1.20$ \\
             & SSG/LRR-$\omega$          & $2.14$ & $1034.9$ & $1.199$ & $1.42$ & $1.78$ \\
  \end{tabular}
  \caption{Friction factor $f_D$, perimeter-averaged friction Reynolds number $\overline{\Rey}_\tau$, centreline velocity $U_c/u_b$, peak secondary speed $V_{\mathrm{sec},\max} = \max(V^2 + W^2)^{1/2}$ and peak secondary streamfunction $|\psi|_{\max}$ in straight square-duct flow. DNS values are evaluated from the published \citet{pirozzoli2018} cross-plane statistics and agree within $0.73\%$ in $\overline{\Rey}_\tau$ and $1.5\%$ in $f_D$ with their table~1 values $\overline{\Rey}_\tau = 150, 519$ and $1055$. $^\dagger$Initialized from a turbulent field at $\Rey_b = 4410$; $^\ddagger$converges to a steady $y \leftrightarrow z$ symmetry-broken branch.}
  \label{tab:duct}
  \end{center}
\end{table}

From uniform initial conditions, $\omega_0$-EBRSM maintains a symmetric eight-vortex turbulent flow at all three Reynolds numbers, with $\omega_0$ vanishing smoothly as $O(s^2)$ with distance $s$ along the $90^\circ$ corner bisector and $R_{ij}$ remaining positive definite throughout despite the slope discontinuity of $d = \min(y + h, z + h)$ along $y = z$ in the lower-left quadrant, where (\ref{eq:mapping}) approximates the exact $4\nu/d^2$ bisector dissipation limit by $2\nu/d^2$. Its Darcy friction factor lies within $1\%$ of DNS at $\Rey_b = 17\,800$ and $40\,000$, and is closer to DNS than SSG/LRR-$\omega$ at $\Rey_b = 4410$ (table~\ref{tab:duct}). Grid refinement from $96^2$ to $160^2$ at $\Rey_b = 17\,800$ changes $f_D$, $V_{\mathrm{sec},\max}$ and $|\psi|_{\max}$ by less than $0.3\%$. Unmodified $\varepsilon$-EBRSM reaches the symmetric eight-vortex turbulent branch from uniform initial conditions at $\Rey_b = 17\,800$ and $40\,000$, matching DNS $f_D$ closely, but relaminarizes at $\Rey_b = 4410$ unless initialized from a turbulent field. At $\Rey_b = 4410$, SSG/LRR-$\omega$ converges to a steady $y \leftrightarrow z$ symmetry-broken branch that persists unchanged both when reflection symmetry is enforced on the wall bisectors and when the wall condition is raised tenfold to Menter's $\omega_w = 60\nu/(\beta_1 y_1^2)$, indicating an intrinsic low-Reynolds-number model bifurcation rather than a solver or wall-condition artefact.

Figure~\ref{fig:duct} compares the cross-plane fields at $\Rey_b = 40\,000$. Both elliptic-blending models capture the outward bulge of the streamwise isovels toward the corner and the near-corner peak in wall shear stress (figure~\ref{fig:duct}\textit{a},\textit{b}). SSG/LRR-$\omega$ misses the near-corner wall-shear peak, dips erroneously toward the wall bisector (figure~\ref{fig:duct}\textit{b}), and recovers less than half of the near-wall anisotropy $R_{zz} - R_{yy}$ along $z = 0$ (figure~\ref{fig:duct}\textit{c}). All three closures under-predict peak secondary velocity at $\Rey_b \ge 17\,800$; along $z = 0$ (figure~\ref{fig:duct}\textit{d}) and in $|\psi|_{\max}$ (table~\ref{tab:duct}), however, SSG/LRR-$\omega$ lies closer to DNS than the elliptic-blending models, which under-predict $|\psi|_{\max}$ by roughly half. This apparent contrast between figure~\ref{fig:duct}(\textit{c}) and figure~\ref{fig:duct}(\textit{d}) arises because the mean streamwise vorticity source depends not solely on the wall-bisector peak of $R_{zz} - R_{yy}$, but on the cross-plane balance between the second spatial derivatives $\partial_{yz}(R_{zz} - R_{yy})$ and $(\partial_{yy} - \partial_{zz})R_{yz}$ \citep{pirozzoli2018,eisfeld2016}. Although both elliptic-blending closures predict the near-wall peak amplitude of $R_{zz} - R_{yy}$ accurately, albeit shifted slightly outward from DNS, their cross-plane stress derivatives under the shared SSG/EBRSM pressure--strain model partially cancel to yield a weaker net corner vorticity source; SSG/LRR-$\omega$ retains larger cross-stream circulation despite distorting near-wall $R_{zz} - R_{yy}$ and the corner wall-shear profile. Because the $96^2$ and $160^2$ solutions agree closely and $\omega_0$- and $\varepsilon$-EBRSM give nearly identical $|\psi|_{\max}$, this under-prediction lies in the shared elliptic-blending stress closure rather than in the scale equation. As shown in \S\,\ref{sec:cherry}, the distorted near-corner wall shear and suppressed normal-stress anisotropy of SSG/LRR-$\omega$ carry directly into three-dimensional corner separation.

\subsection{Backward-facing step}\label{sec:bfs}

In the two-dimensional backward-facing step flow of \citet{driver1985}, separation is fixed at a sharp $90^\circ$ edge and is followed by free shear-layer development, reattachment and recovery toward an equilibrium boundary layer. We consider the parallel-wall configuration with zero top-wall deflection and an expansion ratio of $9:8$ at step-height Reynolds number $\Rey_H = U_{\mathrm{ref}} H/\nu = 36\,000$, where $U_{\mathrm{ref}}$ is the upstream free-stream velocity and $C_f = 2\tau_w/(\rho U_{\mathrm{ref}}^2)$. The upstream boundary layer is matched to the experimental $\Rey_\theta \approx 5000$ at $x/H = -4$, and the measured primary reattachment length is $x_r/H = 6.26 \pm 0.10$.

We compute $\omega_0$-EBRSM, $\varepsilon$-EBRSM and SSG/LRR-$\omega$ on a wall-resolved structured grid of $3.70\times 10^5$ cells with $y_1^+ \le 0.30$ on the horizontal walls and $y_1^+ \le 0.67$ on the step face. Two additional grids of $8.6\times 10^4$ and $3.05\times 10^5$ cells with coarser near-wall spacing are computed for $\omega_0$-EBRSM to test resolution sensitivity.

\begin{figure}
  \centerline{\includegraphics[width=\textwidth]{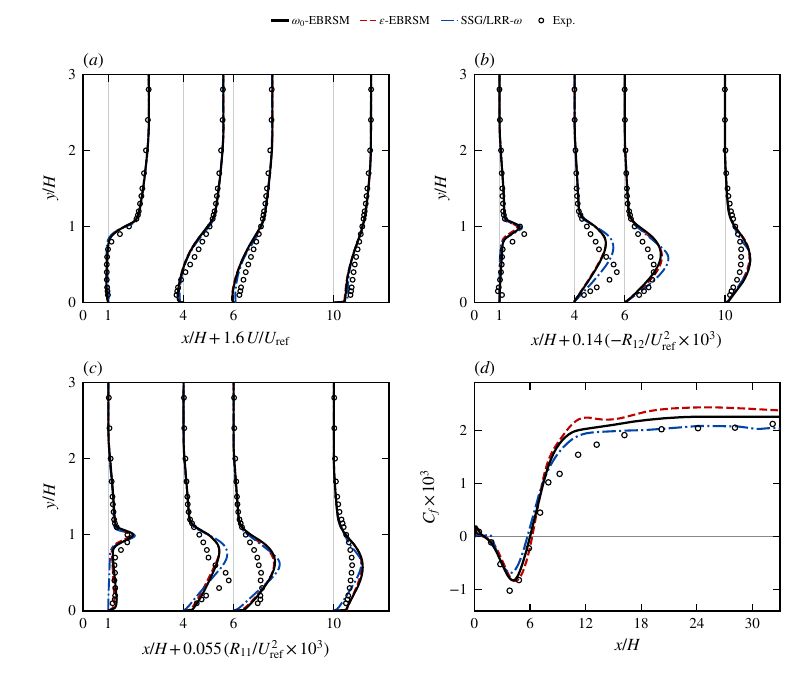}}
  \caption{Backward-facing step flow at $\Rey_H = 36\,000$ on the $3.70\times 10^5$-cell grid compared with the experiment of \citet{driver1985} (open circles): (\textit{a})~mean streamwise velocity $U/U_{\mathrm{ref}}$, (\textit{b})~Reynolds shear stress $-R_{12}/U_{\mathrm{ref}}^2\times 10^3$ and (\textit{c})~streamwise normal stress $R_{11}/U_{\mathrm{ref}}^2\times 10^3$ at $x/H = 1, 4, 6$ and $10$; (\textit{d})~bottom-wall skin-friction coefficient $C_f\times 10^3$.}
  \label{fig:bfs}
\end{figure}

Figure~\ref{fig:bfs} compares mean velocity, Reynolds stresses and bottom-wall skin friction across the recirculation and recovery regions. On the $3.70\times 10^5$-cell grid, both elliptic-blending closures exhibit a mild steady-solver limit-cycle oscillation of at most $0.07H$ in reattachment location. Evaluated at the final steady-iteration state, $x_r/H \approx 6.0$ for $\omega_0$-EBRSM, consistent with the two coarser grids, and $6.2$ for $\varepsilon$-EBRSM, whose oscillation mean also lies inside the experimental uncertainty band, compared with $6.26 \pm 0.10$ in experiment and $5.7$ for SSG/LRR-$\omega$. Thus $\varepsilon$-EBRSM lies within the experimental uncertainty band, $\omega_0$-EBRSM falls slightly short, and SSG/LRR-$\omega$ under-predicts reattachment appreciably. In the separated shear layer at $x/H = 1$ and $4$ (figure~\ref{fig:bfs}\textit{b},\textit{c}), the two elliptic-blending models produce nearly identical profiles and stay closer to experiment in $R_{11}$ than SSG/LRR-$\omega$; however, SSG/LRR-$\omega$ yields smaller profile errors in $U$, especially near $x/H = 6$ (figure~\ref{fig:bfs}\textit{a}), as well as in bottom-wall $C_f$. Downstream of reattachment (figure~\ref{fig:bfs}\textit{d}), both elliptic-blending closures recover $C_f$ faster than experiment over $x/H = 8$--$15$: $\omega_0$-EBRSM climbs smoothly and slightly overshoots the far-downstream $C_f$, while $\varepsilon$-EBRSM shows a mild local hump near $x/H = 12$ and overshoots further, whereas SSG/LRR-$\omega$ tracks recovery closely.

\subsection{Periodic hills}\label{sec:hills}

\begin{figure}
  \centerline{\includegraphics[width=\textwidth]{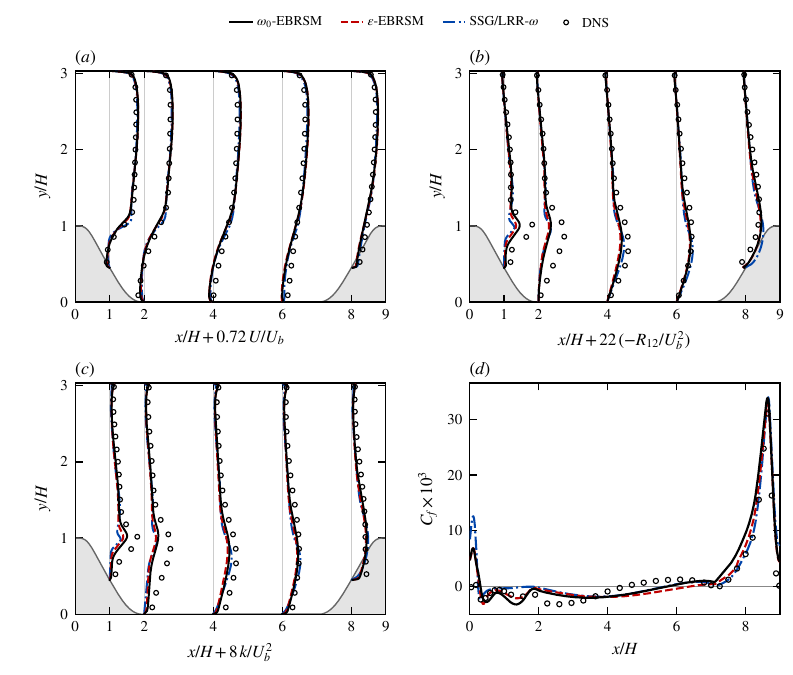}}
  \caption{Periodic-hill flow at $\Rey_H = 10\,595$ on the $480\times 320$ mesh compared with the DNS of \citet{krank2018}: (\textit{a})~streamwise velocity $U/U_b$, (\textit{b})~Reynolds shear stress $-R_{12}/U_b^2$ and (\textit{c})~turbulence kinetic energy $k/U_b^2$ at $x/H = 1, 2, 4, 6, 8$; (\textit{d})~bottom-wall skin-friction coefficient $C_f\times 10^3$.}
  \label{fig:hills}
\end{figure}

Flow over two-dimensional periodic hills at $\Rey_H = U_b H/\nu = 10\,595$, where $U_b$ is the bulk velocity above the hill crest \citep{frohlich2005,krank2018}, combines smooth-wall separation at $x_{\mathrm{sep}}/H = 0.20$, a detached shear layer, reattachment at $x_{\mathrm{reatt}}/H = 4.51 \pm 0.06$ and strong windward acceleration. We compute $\omega_0$-EBRSM, $\varepsilon$-EBRSM and SSG/LRR-$\omega$ on $240\times 160$ and $480\times 320$ grids, with $y_1^+ \le 0.19$ on the fine mesh (figure~\ref{fig:hills}).

Doubling the grid from $240\times 160$ to $480\times 320$ changes reattachment by less than $0.1H$ for both $\omega_0$-EBRSM, at $x_{\mathrm{reatt}} = 5.73H$, and SSG/LRR-$\omega$, at $5.67H$. For $\varepsilon$-EBRSM, second-order turbulence convection requires steady diagonal pseudo-relaxation and continuation from a converged field to avoid steady-solver divergence, yielding $x_{\mathrm{reatt}} = 6.39H$ on the fine mesh, consistent with an undamped first-order upwind solution at $6.36H$ on the coarse mesh. In the detached shear layer at $x/H = 1$ (figure~\ref{fig:hills}\textit{b},\textit{c}), $\omega_0$-EBRSM produces stronger Reynolds shear stress and higher $k$ than $\varepsilon$-EBRSM and SSG/LRR-$\omega$, along with deeper reverse flow in the recirculation bubble closer to DNS, reattaching $0.66H$ earlier than $\varepsilon$-EBRSM. As is typical of steady RANS closures, all three reattach well downstream of the DNS value of $4.51H$ \citep{roy2015,krank2018}, and figure~\ref{fig:hills}(\textit{d}) shows that all three retain positive skin friction at the hill crest where DNS drops nearly to zero, delaying separation onset to $0.25$--$0.31H$. The local skin-friction peak near $x/H \approx 0.10$ reflects flow acceleration over the convex crest shoulder following the flat crest plateau; a weaker positive bump also appears near $x/H = 0.14$ in DNS, whereas steady RANS amplifies it by missing the small plateau separation and carrying higher wall shear across the crest.

In separation onset, at $0.25H$ versus $0.28$--$0.31H$ for the elliptic-blending models, as well as in reattachment, mean-velocity recovery and windward ramp skin friction, SSG/LRR-$\omega$ stays closer to DNS than both elliptic-blending closures (figure~\ref{fig:hills}\textit{a},\textit{d}). Near the windward hill crest ($x/H \approx 8.6$), all three closures reach comparable skin-friction peaks slightly above DNS. Along the accelerating windward foot around $x/H = 8$, however, $\omega_0$-EBRSM exhibits a noticeable $C_f$ overshoot above both DNS and $\varepsilon$-EBRSM. As quantified via targeted diagnostic ablations in \S\,\ref{sec:disc_noneq}, the shorter bubble and elevated windward $C_f$ stem partly from the omitted $k$-diffusion remainder in (\ref{eq:omega0_eqn}), reinforced by near-wall production blending and positive cross-diffusion clipping along the accelerating ramp, advecting higher $k$ and lower $\omega$ onto the windward face.

\subsection{Three-dimensional asymmetric diffuser}\label{sec:cherry}

We consider Diffuser~1 of \citet{cherry2008,cherry2009} and \citet{ohlsson2010} at $\Rey_b = U_b H/\nu = 10\,000$, based on the inlet height $H$ and bulk velocity $U_b$. The asymmetric duct has length $L = 15H$, a rectangular inlet cross-section of $H \times 3.33H$ with aspect ratio $3.33$, a top wall inclined at $11.3^\circ$ and a side wall at $2.56^\circ$, expanding to a $4H \times 4H$ square exit at $x/H = 15$. Separation starts in the upper-right corner and spreads across the upper expanding wall by $x/H \approx 8$; the DNS yields an exit pressure recovery of $C_p = 0.563$ at $x/H = 14.5$ and $\Delta C_p = 0.569$ near $x/H = 15$, versus $0.587$ in experiment \citep{ohlsson2010,hajaali2022}.

\begin{figure}
  \centerline{\includegraphics[width=\textwidth]{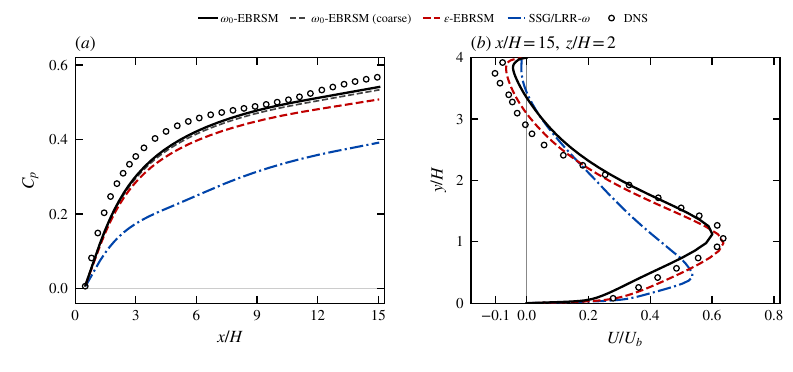}}
  \caption{Cherry Diffuser~1 at $\Rey_b = 10\,000$ compared with \citet{ohlsson2010} DNS: (\textit{a})~streamwise pressure recovery $C_p(x/H)$, including the $7.53\times 10^5$-cell mesh for $\omega_0$-EBRSM; (\textit{b})~streamwise velocity $U/U_b$ along the exit midplane $x/H = 15$, $z/H = 2$.}
  \label{fig:cherry_cp}
\end{figure}

\begin{figure}
  \centerline{\includegraphics[width=\textwidth]{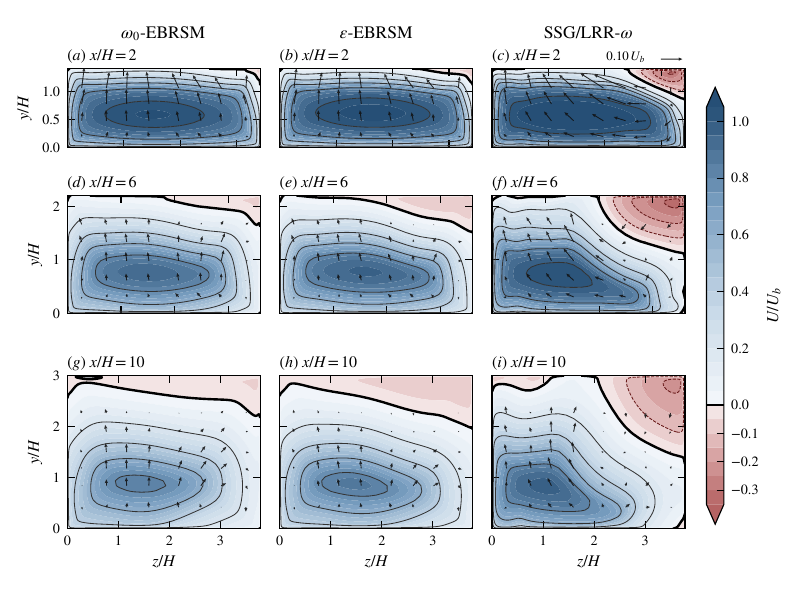}}
  \caption{Streamwise development of streamwise velocity $U/U_b$ and cross-plane secondary-flow vectors $(W, V)/U_b$ at $x/H = 2, 6$ and $10$ in Cherry Diffuser~1: (\textit{a},\textit{d},\textit{g})~$\omega_0$-EBRSM; (\textit{b},\textit{e},\textit{h})~$\varepsilon$-EBRSM; (\textit{c},\textit{f},\textit{i})~SSG/LRR-$\omega$. Bold solid curve marks $U = 0$; solid contours show positive velocity at intervals of $0.2$ and dashed contours show negative velocity at intervals of $-0.1$. All panels share the $0.10\,U_b$ reference vector shown above (\textit{c}); DNS cross-plane contours from \citet{ohlsson2010} are compared at the exit plane in figure~\ref{fig:cherry_exit}.}
  \label{fig:cherry_evol}
\end{figure}

\begin{figure}
  \centerline{\includegraphics[width=\textwidth]{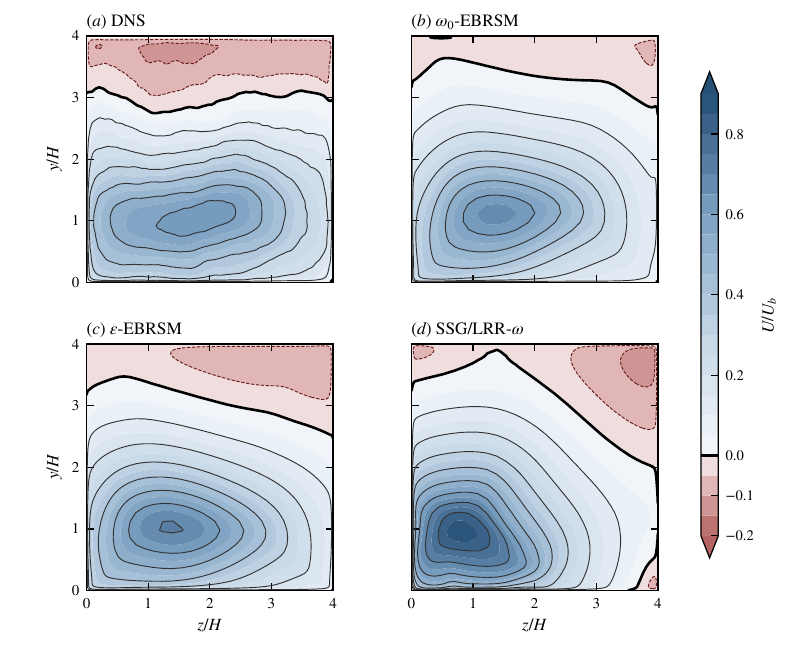}}
  \caption{Contours of streamwise velocity $U/U_b$ at the exit plane $x/H = 15$ of Cherry Diffuser~1: (\textit{a})~DNS \citep{ohlsson2010}; (\textit{b})~$\omega_0$-EBRSM; (\textit{c})~$\varepsilon$-EBRSM; (\textit{d})~SSG/LRR-$\omega$. Bold solid curve marks $U = 0$; solid contours show positive velocity at intervals of $0.1$ and dashed contours show negative velocity at intervals of $-0.05$.}
  \label{fig:cherry_exit}
\end{figure}

The calculations use a structured $280\times 75\times 85$ mesh of $1.79\times 10^6$ cells with $y_1^+ \le 0.59$ on all four walls across all closures, and a globally coarsened $210\times 56\times 64$ mesh of $7.53\times 10^5$ cells with $y_1^+ \le 0.71$ for $\omega_0$-EBRSM to test grid sensitivity (figures~\ref{fig:cherry_cp}--\ref{fig:cherry_exit}). Each closure uses a fully developed turbulent inlet profile at $x/H = -5$ from its own periodic rectangular-duct precursor, and all three converge to steady solutions on the $1.79\times 10^6$-cell mesh. As in \citet{ohlsson2010}, the pressure coefficient $C_p$ is evaluated on the flat bottom wall relative to $x/H = 0.45$.

Figure~\ref{fig:cherry_cp} shows that $\omega_0$-EBRSM predicts $C_{p,\mathrm{exit}} = 0.536$ at $x/H = 14.5$, versus $0.563$ in DNS, closer to DNS than $\varepsilon$-EBRSM at $0.503$, while both elliptic-blending closures outperform SSG/LRR-$\omega$ at $0.386$ by a wide margin. Along the exit midplane (figure~\ref{fig:cherry_cp}\textit{b}), both elliptic-blending models follow the DNS velocity profile closely; across the full exit plane, their velocity r.m.s.\ errors of $0.05$--$0.06$ are less than half the $0.14$ error of SSG/LRR-$\omega$. Coarsening the mesh to $7.53\times 10^5$ cells shifts $\omega_0$-EBRSM $C_{p,\mathrm{exit}}$ by less than $0.01$, far smaller than its $0.15$ pressure-recovery margin over SSG/LRR-$\omega$.

Downstream development of the separated flow is shown in figures~\ref{fig:cherry_evol} and \ref{fig:cherry_exit}, consistent with the elliptic-blending diffuser assessment of \citet{manceau2015}. Because the flow enters the diffuser from a fully developed rectangular duct, SSG/LRR-$\omega$ inherits the missed near-corner wall-shear peak and suppressed near-wall normal-stress anisotropy observed in \S\,\ref{sec:duct}. Already at $x/H = 2$, it forms a strong reverse-flow pocket with $U_{\min}/U_b \approx -0.31$ in the upper-right corner; the resulting adverse pressure imbalance and cross-stream circulation inside the expanding section then pull separation downward along the $2.56^\circ$ right wall over $x/H = 6$--$10$ (figure~\ref{fig:cherry_evol}\textit{c},\textit{f},\textit{i}). With both elliptic-blending closures, preserved near-wall blocking and corner anisotropy keep onset at $x/H = 2$ mild, with $U_{\min}/U_b \approx -0.06$ to $-0.09$, and reversed flow spreads smoothly across the $11.3^\circ$ top wall over $x/H = 6$--$10$ (figure~\ref{fig:cherry_evol}\textit{a},\textit{d},\textit{g} and \textit{b},\textit{e},\textit{h}).

At the exit plane $x/H = 15$ (figure~\ref{fig:cherry_exit}), both elliptic-blending models reproduce the DNS flow topology closely, with attached lower-half jets near $U/U_b \approx 0.67$--$0.71$, versus $0.64$ in DNS, and a broad reversed-flow zone spanning the top wall (figure~\ref{fig:cherry_exit}\textit{a}--\textit{c}). Consistent with the shorter separation bubbles seen in the periodic-hill and backward-facing-step flows (\S\,\ref{sec:disc_noneq}), the non-equilibrium $\omega$-equation shift produces a slightly smaller top-wall separation zone in $\omega_0$-EBRSM that places its exit pressure recovery closer to DNS, whereas peak backflow in $\varepsilon$-EBRSM lies slightly closer to DNS; the decisive topological improvement over SSG/LRR-$\omega$ belongs to the shared elliptic-blending stress closure. SSG/LRR-$\omega$ instead shifts primary separation onto roughly half of the right wall, pushes the jet into the lower-left corner and forms a small lower-right corner bubble (figure~\ref{fig:cherry_exit}\textit{d}), separating about two-thirds of the right wall in total.

\FloatBarrier
\section{Supersonic and hypersonic boundary layers}\label{sec:comp}

The equations of \S\,\ref{sec:formulation} and constants (\ref{eq:const_ssg})--(\ref{eq:const_w0}) are applied without explicit compressibility corrections to five zero-pressure-gradient isothermal-wall boundary layers from the DNS database of \citet{zhang2018}, following the flat-plate benchmark of \citet{yin2026compressibility}. The cases M2p5, M6Tw076, M8Tw048, M6Tw025 and M14Tw018 span $\Ma_\infty = 2.50$--$13.64$ and wall-to-recovery temperature ratios $T_w/T_r = 0.18$--$1.00$ (table~\ref{tab:hypersonic}), where $\Rey_\tau = \rho_w u_\tau \delta_{99}/\mu_w$, $C_f = 2\tau_w/(\rho_e u_e^2)$ is based on the local boundary-layer edge dynamic pressure, and $B_q = q_w/(\rho_w c_p u_\tau T_w)$ with $-B_q > 0$ denotes heat transfer into a cooled wall. Each plate uses uniform free-stream inflow, non-reflecting top boundaries and the wall-resolved structured grids of \citet{yin2026compressibility} with $y_1^+ \le 0.40$ and $100$--$151$ cells across $\delta_{99}$; profiles are extracted where $\delta_{99}$ matches the DNS values of $7.7$, $23.8$, $35.2$, $3.6$ and $66.1\,\mathrm{mm}$.

Both $\omega_0$-EBRSM and SSG/LRR-$\omega$ use the \citet{yin2026compressibility} free-stream turbulence intensity of $0.1\%$ and eddy-viscosity ratio $\mu_{t,\infty}/\mu_\infty = 0.05$, giving $\Rey_{t,\infty} = k_\infty^2/(\nu_\infty\varepsilon_\infty) = 0.56 \ll C_T^2$. As noted in \S\,\ref{sec:omega0_eqn}, unmodified $\varepsilon$-EBRSM extinguishes free-stream $k$ ahead of the leading edge when $\Rey_{t,\infty} < C_T^2$ because its Kolmogorov bound slows dissipation decay; its runs therefore use the same $0.1\%$ turbulence intensity at $\Rey_{t,\infty} = 60 > C_T^2$, together with streamwise-extended plates for M8Tw048 and M6Tw025 where transition occurs further downstream.

The working fluid is a calorically perfect gas with $\Pran = 0.71$ and Sutherland viscosity. For these two-dimensional boundary layers, the turbulent heat flux in both elliptic-blending closures uses the thin-layer form \citep{batten1999,durbin1993}
\begin{equation}\label{eq:alpha_t}
  q_i^t = -\Gamma_t\frac{\partial \tilde{h}}{\partial x_i},
  \qquad
  \Gamma_t = \frac{\bar{\rho}\,C_\mu^{\mathrm{EB}}\,\tilde{R}_{nn}\,\tau}{\Pran_t},
  \qquad
  \tilde{R}_{nn} = n_i \tilde{R}_{ij} n_j,
\end{equation}
where $\tilde{h}$ is the Favre-averaged static enthalpy and $\Pran_t = 0.85$. Because $\tilde{R}_{nn} \sim y^4$ near walls, (\ref{eq:alpha_t}) damps $\Gamma_t$ rapidly in the sublayer while yielding an effective outer turbulent Prandtl number $\Pran_{t,\mathrm{eff}} = [c_\tau^2/(C_\mu^{\mathrm{EB}} c_{22})]\Pran_t \approx 0.92$ under the quasi-linear SSG equilibrium. We retain the standard nominal value $\Pran_t = 0.85$ rather than lowering it to force $\Pran_{t,\mathrm{eff}} = 0.85$ in the logarithmic layer, both to keep the thermal constant uncalibrated across all three closures and because hypersonic cold-wall DNS exhibits a wall-normal variation of $\Pran_t$ from roughly $0.9$--$1.0$ near the wall to $0.75$--$0.85$ in the logarithmic layer \citep{huang1995,zhang2018}; reducing a constant $\Pran_t$ to suppress the outer temperature overshoot would consequently under-predict the near-wall aerodynamic-heating peaks and wall heat flux. SSG/LRR-$\omega$ uses its standard isotropic diffusivity $\Gamma_t = \bar{\rho}k/(\omega\Pran_t)$ with $\Pran_t = 0.85$; comparisons between $\omega_0$- and $\varepsilon$-EBRSM thus isolate the scale equation directly, whereas comparisons with SSG/LRR-$\omega$ reflect the combined stress, scale and thermal closures.

\begin{table}
  \begin{center}
  \def~{\hphantom{0}}
  \setlength{\tabcolsep}{6pt}
  \begin{tabular}{lcclccc}
    Case & $\Ma_\infty$ & $T_w/T_r$ & Model & $\Rey_\tau$ & $C_f\times 10^3$ & $-B_q$ \\[3pt]
    M2p5     & $~2.50$ & $1.00$ & DNS                     & $510$ & $2.310$ & $0.00~$ \\
             &         &        & $\omega_0$-EBRSM        & $493$ & $2.177$ & $0.00~$ \\
             &         &        & $\varepsilon$-EBRSM     & $486$ & $2.116$ & $0.00~$ \\
             &         &        & SSG/LRR-$\omega$        & $471$ & $1.992$ & $0.00~$ \\[4pt]
    M6Tw076  & $~5.86$ & $0.76$ & DNS                     & $453$ & $0.984$ & $0.02~$ \\
             &         &        & $\omega_0$-EBRSM        & $464$ & $0.922$ & $0.015$ \\
             &         &        & $\varepsilon$-EBRSM     & $451$ & $0.874$ & $0.015$ \\
             &         &        & SSG/LRR-$\omega$        & $452$ & $0.876$ & $0.014$ \\[4pt]
    M8Tw048  & $~7.87$ & $0.48$ & DNS                     & $480$ & $0.768$ & $0.06~$ \\
             &         &        & $\omega_0$-EBRSM        & $482$ & $0.744$ & $0.059$ \\
             &         &        & $\varepsilon$-EBRSM     & $476$ & $0.728$ & $0.059$ \\
             &         &        & SSG/LRR-$\omega$        & $475$ & $0.725$ & $0.057$ \\[4pt]
    M6Tw025  & $~5.84$ & $0.25$ & DNS                     & $450$ & $1.713$ & $0.14~$ \\
             &         &        & $\omega_0$-EBRSM        & $461$ & $1.674$ & $0.132$ \\
             &         &        & $\varepsilon$-EBRSM     & $480$ & $1.805$ & $0.137$ \\
             &         &        & SSG/LRR-$\omega$        & $465$ & $1.699$ & $0.132$ \\[4pt]
    M14Tw018 & $13.64$ & $0.18$ & DNS                     & $646$ & $0.408$ & $0.19~$ \\
             &         &        & $\omega_0$-EBRSM        & $713$ & $0.406$ & $0.177$ \\
             &         &        & $\varepsilon$-EBRSM     & $738$ & $0.429$ & $0.182$ \\
             &         &        & SSG/LRR-$\omega$        & $743$ & $0.434$ & $0.180$ \\
  \end{tabular}
  \caption{Integral quantities in the \citet{zhang2018} supersonic and hypersonic boundary layers at matched $\delta_{99}$, with local-edge skin-friction coefficient $C_f = 2\tau_w/(\rho_e u_e^2)$ and wall heat-transfer parameter $-B_q$. The DNS values of $-B_q$ are listed to the published precision of \citet{zhang2018}.}
  \label{tab:hypersonic}
  \end{center}
\end{table}

\begin{figure}
  \centerline{\includegraphics[width=\textwidth]{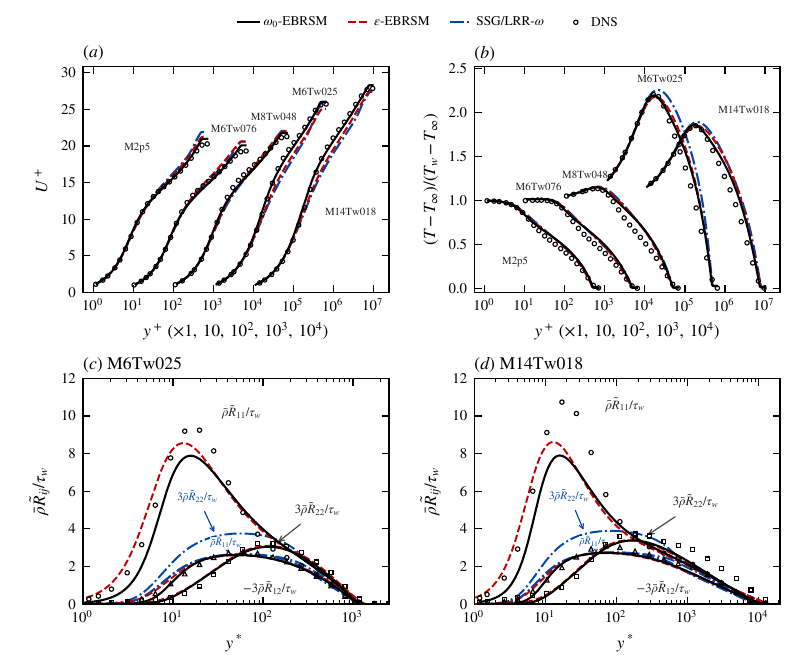}}
  \caption{Supersonic and hypersonic boundary layers of \citet{zhang2018} compared at the equal-$\delta_{99}$ stations of table~\ref{tab:hypersonic}: (\textit{a})~mean velocity $U^+$ and (\textit{b})~normalized temperature $(T - T_\infty)/(T_w - T_\infty)$ against wall-normal coordinate $y^+$ \citep{yin2026compressibility}, shifted horizontally in $y^+$ by factors of $1, 10, 10^2, 10^3$ and $10^4$ for M2p5, M6Tw076, M8Tw048, M6Tw025 and M14Tw018, respectively; (\textit{c},\textit{d})~density-weighted Reynolds stresses against the semi-local coordinate $y^*$ at M6Tw025 and M14Tw018: $\bar{\rho}\tilde{R}_{11}/\tau_w$, $3\bar{\rho}\tilde{R}_{22}/\tau_w$ and $-3\bar{\rho}\tilde{R}_{12}/\tau_w$, with DNS shown as circles, squares and triangles, respectively.}
  \label{fig:hypersonic}
\end{figure}

Across all five regimes down to $\Ma_\infty = 13.64$ and $T_w/T_r = 0.18$, $\omega_0$-EBRSM maintains consistent integral accuracy without compressibility corrections (table~\ref{tab:hypersonic}). Its skin-friction error remains between $-6.3\%$ and $-0.5\%$ across all five regimes, a total spread of $5.8$ percentage points, matching DNS within $0.5\%$ at M14Tw018.

At adiabatic M2p5, all three closures under-predict $C_f$ because the outer density-gradient factor $1 + \tfrac{5}{2}g_\rho > 1$ in (\ref{eq:varrho_diff}) lowers $\kappa_{\mathrm{eff}}$ and lifts $U^+$ above DNS in the outer layer \citep{huang1995,catris2000}. As wall cooling intensifies, both $\varepsilon$-EBRSM and SSG/LRR-$\omega$ drift strongly upward in skin friction (table~\ref{tab:hypersonic}). On the weaker-cooling cases M2p5--M8Tw048, $\varepsilon$-EBRSM already runs $2$--$5$ percentage points below $\omega_0$-EBRSM, reaching $-11.2\%$ at M6Tw076, before swinging upward by more than $13$ percentage points relative to M2p5 to overshoot $C_f$ by $+5.4\%$ at M6Tw025 and $+5.1\%$ at M14Tw018, a total spread of $16.6$ percentage points across the five regimes. Starting from a low adiabatic baseline of $-13.8\%$ at M2p5, SSG/LRR-$\omega$ climbs monotonically to $+6.4\%$ at M14Tw018, a $20.1$-point spread; its near-zero error of $-0.8\%$ at M6Tw025 therefore reflects cancellation between that low adiabatic baseline and an upward cooled-wall bias.

Figure~\ref{fig:hypersonic}(\textit{a},\textit{b}) compares the mean velocity and temperature profiles across all five regimes. Here $\omega_0$-EBRSM tracks DNS closely in $U^+(y^+)$ and captures both the amplitude and location of the aerodynamic-heating temperature peaks, with a logarithmic-layer temperature overshoot that becomes noticeable at M14Tw018, attributable to constant $\Pran_t = 0.85$ and $\Pran_{t,\mathrm{eff}} \approx 0.92$. Under strong wall cooling at M6Tw025 and M14Tw018, SSG/LRR-$\omega$ sags sharply below DNS across the buffer and lower logarithmic layers and overshoots outer temperature more strongly, whereas $\varepsilon$-EBRSM preserves accurate temperature peaks through (\ref{eq:alpha_t}) but shifts visibly below DNS in velocity. This ordering directly reflects the inner-layer behaviour identified in \S\,\ref{sec:semilocal}: below the cooled-wall temperature peak, singular $k$--$\omega$ sublayer diffusion collapses in SSG/LRR-$\omega$ \citep{huang1995,hasan2025,yin2026compressibility}, the unconstrained $\varepsilon$ transport in $\varepsilon$-EBRSM undergoes an additional cooling-induced drop in $(\varepsilon/k)/(2\nu/y^2)$ across $y^* = 3$--$5$, and the algebraic mapping (\ref{eq:mapping_ystar}) holds $(\varepsilon/k)/(2\nu/y^2)$ invariant in $\omega_0$-EBRSM. Tying $\Gamma_t$ to the wall-blocked stress $\tilde{R}_{nn}$ in (\ref{eq:alpha_t}) simultaneously keeps the near-wall temperature peaks accurate in both elliptic-blending closures.

Figures~\ref{fig:hypersonic}(\textit{c},\textit{d}) compare the density-weighted Reynolds stresses against $y^*$ at M6Tw025 and M14Tw018. Both elliptic-blending closures reproduce the shear and wall-normal stresses closely and preserve the sharp buffer-layer peak of $\bar{\rho}\tilde{R}_{11}/\tau_w$ near $y^* \approx 13$--$16$. Consistent with single-point semi-local scaling, both hold this peak nearly invariant around $7.9$--$8.6$ rather than reproducing the DNS growth with semi-local Reynolds number $\Rey_\tau^*$ and wall cooling, from $8.3$ at M2p5 to $10.8$ at M14Tw018 \citep{zhang2018}. Across all five regimes, SSG/LRR-$\omega$ retains its incompressible near-wall anisotropy defect, depressing the streamwise stress peak below $3$ far from the wall while strongly over-predicting the wall-normal stress.

\section{Discussion}\label{sec:discussion}

The $\omega_0$ formulation changes the scale representation within a fixed elliptic-blending stress closure. Below we isolate the calibration and non-equilibrium transport mechanisms behind its departures from $\varepsilon$-EBRSM, separate scale-representation effects from those of the shared stress and thermal closures, and summarize numerical convergence and practical trade-offs across solvers.

\subsection{Buffer-layer calibration and non-equilibrium scale transport}\label{sec:disc_calib}\label{sec:disc_noneq}

Outer coefficients $(\alpha_{\omega,2}, \beta_\omega, \sigma_\omega, C_{cd})$ are fixed by (\ref{eq:omega_exact}), so homogeneous equilibria and $\kappa_{\mathrm{RSM}} = 0.385$ require no tuning; only the buffer-layer dissipation level is adjusted. In $\varepsilon$-EBRSM, that balance relies on $A_1(1 - \alpha^3)P/\varepsilon$, which strongly governs attached-wall skin friction yet has little direct effect in detached shear layers where $\alpha \to 1$. In $\omega_0$-EBRSM, the mapping (\ref{eq:mapping}) and cubic-$\alpha$ blending (\ref{eq:blended_coeff}) with fixed $\alpha_{\omega,1} = 5/9$ supply this buffer-layer balance with a linear production source. As in \citet{durbin2026omega}, $A$ tunes the logarithmic-law intercept smoothly; choosing $A = 0.02 < \beta^*/2$ matches channel skin friction within $1\%$ across $\Rey_\tau = 180$--$2000$. Retaining the standard inner coefficient $\alpha_{\omega,1} = 5/9$ rather than a constant $\alpha_\omega = 0.44$ supplies a near-wall production level comparable to Manceau's $A_1$ term, keeping the calibrated mapping cutoff $A = 0.02$ confined to the viscous and lower buffer layers; setting $\alpha_\omega \equiv 0.44$ would require a much smaller $A$ to maintain the channel logarithmic-law intercept, pushing the mapping transition further into the outer layer. Meanwhile, the $\alpha^3$ weighting of $D_{k\omega}$ keeps cross-diffusion negligible inside the viscous sublayer.

Across attached equilibrium flows, $\omega_0$- and $\varepsilon$-EBRSM agree closely (\S\,\ref{sec:edge}). In separated flows (\S\,\ref{sec:incomp}), however, $\omega_0$-EBRSM yields stronger detached shear layers, shorter separation bubbles, higher diffuser pressure recovery and elevated windward skin friction on periodic hills. Controlled ablations on the $240\times 160$ periodic-hill mesh isolate the contributing differences between (\ref{eq:omega_exact}) and (\ref{eq:omega0_eqn}). Setting $\sigma_\varepsilon = \sigma_k$ in $\varepsilon$-EBRSM to remove the $(\sigma_\varepsilon^{-1} - \sigma_k^{-1}) = -0.130$ $k$-diffusion remainder, which acts as a positive $\omega$ source near the shear-layer kinetic-energy maximum where turbulent $k$-diffusion is negative, shifts reattachment from its second-order baseline of $6.28H$ to $6.12H$ at $\sigma_\varepsilon = \sigma_k = 1.0$ and, while preserving $\kappa_{\mathrm{RSM}}$, to $6.00H$ at $\sigma_k = \sigma_\varepsilon = 1.15$; this accounts for $27\%$ to $47\%$ of the $0.60H$ gap to $\omega_0$-EBRSM at $5.68H$ and $20\%$ to $43\%$ of the windward $C_f$ increase at $x/H = 8$. Disabling the near-wall $A_1$ source in $\varepsilon$-EBRSM adds a further $-0.12H$ shift, or $20\%$ of the gap, whereas removing the $\max(\cdot, 0)$ clip on $D_{k\omega}$ in $\omega_0$-EBRSM destroys realizability and admits no steady solution because unclipped cross-diffusion is strongly negative along the accelerating windward face. Both the higher diffuser pressure recovery and the periodic-hill windward overshoot therefore share a single origin, namely omitting the $k$-diffusion remainder in the shear-layer core, replacing the near-wall $A_1$ source with linear $\alpha_\omega(\alpha)$ blending and clipping negative cross-diffusion; they represent a two-sided structural consequence of adopting the Menter-type outer $\omega$ equation rather than a uniformly beneficial physical mechanism.

The windward-ramp skin-friction overshoot on the periodic hills (\S\,\ref{sec:hills}) reflects this combined upstream and ramp-layer mechanism rather than excessive local $\omega_0$ production. Earlier reattachment and stronger shear-layer turbulence advect higher $k$ and lower $\omega$ onto the accelerating windward face, where the favourable pressure gradient suppresses local production well below dissipation and clipping removes negative cross-diffusion. With local production weak, near-wall $\omega$ is governed by upstream advection and wall-normal diffusion, sustaining higher $k$, a fuller inner velocity profile and elevated wall shear relative to $\varepsilon$-EBRSM; in SSG/LRR-$\omega$, the much larger singular wall $\omega$ suppresses near-wall $k$ and keeps ramp friction lower. Low-$P/\varepsilon$ wall layers therefore behave differently when streamwise advection is absent, as in the rotating channel (\S\,\ref{sec:rotchan}). There, rotational stabilization lowers $P/\varepsilon$ locally into $0 < P/\varepsilon < 1.23$ across the cyclonic buffer layer prior to the transition: Manceau's $A_1(1 - \alpha^3)P/\varepsilon$ factor relaxes automatically in $\varepsilon$-EBRSM, whereas linear $\alpha_\omega(\alpha)$ blending in (\ref{eq:blended_coeff}) stays near $5/9$, sustaining stronger local scale production and triggering the abrupt one-sided cyclonic relaminarization earlier in $\mathit{Ro}$ (figure~\ref{fig:rotchan}\textit{a}).

\subsection{Scale representation, stress closure and high-speed scaling}\label{sec:disc_scope}

Direct comparison of $\omega_0$- and $\varepsilon$-EBRSM across all eight flows separates scale-representation effects from those of the shared stress and thermal closures. This distinction is clearest in the cooled high-speed boundary layers of \S\,\ref{sec:comp}. In two-equation $k$--$\omega$ closures, the regular $\omega_0$ mapping is required to restore cooled-wall accuracy \citep{durbin2026omega}. Within the elliptic-blending closure, both $\omega_0$- and $\varepsilon$-EBRSM preserve accurate near-wall temperature peaks and semi-local stress collapse across all five regimes through the shared elliptic-blending stress and wall-normal heat-flux closures (\ref{eq:alpha_t}), and both share the same outer $1 + \tfrac{5}{2}g_\rho$ logarithmic-layer scaling (\ref{eq:varrho_diff}).

Under strong wall cooling at M6Tw025 and M14Tw018, however, the inner-layer scale representation separates the two closures directly: (\ref{eq:mapping_ystar})--(\ref{eq:wall_flux_w0}) together with $\alpha^3$-suppressed inner cross-diffusion keep $\omega_0$-EBRSM aligned with the DNS velocity profiles and limit its skin-friction spread to roughly $6$ percentage points across all five regimes, whereas $\varepsilon$-EBRSM develops a visible buffer-layer velocity downward shift and a $17$-percentage-point spread in $C_f$. SSG/LRR-$\omega$, combining Menter's blended singular $\omega$ equation with isotropic heat diffusivity, drifts by about $20$ percentage points in $C_f$ with larger buffer-layer velocity collapse, stronger temperature overshoots and persistent near-wall stress-anisotropy deficits. The remaining high-speed discrepancies shared by both elliptic-blending closures, namely the missing high-$\Rey_\tau^*$ and cooled-wall amplification of the $\bar{\rho}\tilde{R}_{11}/\tau_w$ peak relative to hypersonic DNS and the noticeable logarithmic-layer temperature overshoot, belong to single-point semi-local stress scaling and constant $\Pran_t = 0.85$, which gives $\Pran_{t,\mathrm{eff}} \approx 0.92$ in (\ref{eq:alpha_t}).

The same boundary holds in incompressible flow. The gains of elliptic blending over SSG/LRR-$\omega$ carry over unchanged from $\varepsilon$ to $\omega_0$. These include the buffer-layer $R_{11}^+$ peak and sublayer scalings, sustained anti-cyclonic Coriolis production in rotating channels, near-corner wall-shear recovery in square ducts and top-wall separation in Cherry Diffuser~1. Equally, the under-predicted $|\psi|_{\max}$ in high-Reynolds-number square ducts and the weaker zero-pressure-gradient wake belong to the shared elliptic-blending stress closure.

\subsection{Numerical convergence and practical trade-offs}\label{sec:disc_num}

Across the three solvers tested in \S\,\ref{sec:channel}--\ref{sec:comp}, the scale representation governs iterative robustness and initialization sensitivity cleanly. In the one-dimensional channel (\S\,\ref{sec:disc_conv}), SSG/LRR-$\omega$ converges fastest at the cost of strong near-wall grid and wall-factor sensitivity, whereas unmodified $\varepsilon$-EBRSM attains a grid-independent plateau but loses fine-mesh Picard stability under standard under-relaxation unless $\lambda_{\mathrm{scale}}$ is raised toward unity. In two- and three-dimensional steady SIMPLE computations (\S\,\ref{sec:zpg} and \S\,\ref{sec:incomp}), unmodified $\varepsilon$-EBRSM still converges without artificial stabilization on the flat plate, the square duct at $\Rey_b \ge 17\,800$, the backward-facing step and the three-dimensional diffuser, but relaminarizes from uniform initialization in the $\Rey_b = 4410$ duct and requires steady diagonal pseudo-relaxation together with continuation under second-order convection on the periodic hills. In the compressible flat-plate boundary layers (\S\,\ref{sec:comp}), its Kolmogorov-bounded destruction further extinguishes free-stream $k$ when $\Rey_{t,\infty} < C_T^2$, requiring elevated $\Rey_{t,\infty}$ and extended plates in two regimes. By decoupling the sublayer scale condition from $k_1$ and making destruction $-\bar{\rho}\beta_\omega\omega_0^2$ independent of $\tau$, $\omega_0$-EBRSM converges across the full eight-flow matrix without artificial stabilization, from uniform or standard precursor initializations and at low $\Rey_{t,\infty}$, aside from the mild steady-solver limit-cycle oscillation of at most $0.07H$ shared with $\varepsilon$-EBRSM on the finest backward-facing-step mesh.

Reintroducing the nearest-wall Euclidean distance $d$ in (\ref{eq:mapping}) gives up the strict wall-distance-free character of $\varepsilon$-EBRSM (\S\,\ref{sec:omega0_eqn}): $d$ has a slope discontinuity along concave corner bisectors where (\ref{eq:mapping}) approximates the exact $4\nu/d^2$ two-wall limit by $2\nu/d^2$, ignores opposing-wall overlap in ultra-narrow passages and requires updating on moving meshes. Nevertheless, $d$ is a purely geometric field already computed in general-purpose CFD codes, and its trade-off is offset by homogeneous Dirichlet wall conditions on all turbulence variables, analytical cancellation of $k$ from the sublayer stress sinks and semi-local wall-mapping invariance across solvers, while non-local stress blocking remains governed by the elliptic equation (\ref{eq:alpha_eqn}). Because (\ref{eq:mapping}) avoids both the wall-stress parameter $y^+$ required by the additive regularization of \citet{chedevergne2025} and wall-stress boundary conditions on $\omega_0$, the formulation stays regular at separation points, reattachment lines and three-dimensional corners (\S\,\ref{sec:duct}--\ref{sec:cherry}).

\section{Conclusions}\label{sec:conclusions}

An elliptic-blending Reynolds-stress model with a regular wall-vanishing scale variable, $\omega_0$-EBRSM, has been constructed from $\varepsilon$-EBRSM by replacing $\varepsilon$ with a regular variable $\omega_0$ so that all turbulence variables vanish at solid walls. The original stress and elliptic-blending equations are retained, and an algebraic wall-distance mapping with a single-parameter exponential cutoff enforces $\varepsilon/k \to 2\nu/d^2$ using local kinematic viscosity. This mapping cancels $k$ identically from the sublayer stress sinks, preserves two-component wall asymptotics and finite Kolmogorov scales, and maintains exact semi-local wall-mapping invariance without wall-reference parameters, at the explicit trade-off of reintroducing the nearest-wall distance $d$. Reusing the cubic elliptic-blending factor $\alpha^3$ and Wilcox's standard inner production coefficient $\alpha_{\omega,1} = 5/9$ as fixed structural choices replaces the quadratic $A_1$ source alongside one newly calibrated mapping constant $A = 0.02$, while preserving homogeneous equilibria and the logarithmic slope.

Comparisons across eight canonical, separated and high-speed flows separate representation-invariant closure physics from scale-equation effects. Behaviour governed by the shared elliptic-blending stress and wall-normal heat-flux closures carries over unchanged: near-wall stress anisotropy, anti-cyclonic Coriolis production, corner wall-shear recovery, top-wall diffuser separation and cooled high-speed temperature and semi-local stress profiles without explicit compressibility corrections to the stress and scale equations. Shared shortcomings belong to the same closures, namely weak high-Reynolds-number duct circulation, a shallow flat-plate wake, the missing high-$\Rey_\tau^*$ and cooled-wall amplification of the density-weighted streamwise stress peak relative to hypersonic DNS, and a noticeable logarithmic-layer temperature overshoot under constant $\Pran_t$. Directly altered by the $\omega_0$ formulation are fine-mesh segregated stability on the grid-independent plateau, cooled-wall inner-layer velocity fidelity and lower skin-friction drift, and non-equilibrium scale transport. Relative to $\varepsilon$-EBRSM, adopting the standard Menter-type outer $\omega$ equation without the $k$-diffusion remainder, together with linear near-wall production blending and clipped cross-diffusion, produces stronger detached shear layers and shorter separation zones, yielding both slightly higher diffuser pressure recovery and elevated windward skin friction on periodic hills, while linear $\alpha_\omega(\alpha)$ blending triggers an earlier, sharper one-sided relaminarization transition on the stabilized wall of a rotating channel. The primary contribution of $\omega_0$-EBRSM is thus regularizing the scale equation and wall boundary conditions without sacrificing the near-wall physical fidelity of $\varepsilon$-EBRSM, rather than uniformly improving accuracy across all non-equilibrium flows.

Two directions follow directly for future work. Within the $\omega_0$ equation, scale transport in strongly non-equilibrium wall layers warrants closer attention, both where upstream shear-layer advection depresses near-wall $\omega$ under strong favourable pressure gradients and where rotational stabilization lowers $P/\varepsilon$ without advection. Beyond the scale variable, reducing the remaining high-speed and high-Reynolds-number discrepancies requires variable-$\Pran_t$ heat-flux modelling on strongly cooled walls and improved pressure--strain representation of secondary motions and outer-layer normal stresses.

\backsection[Acknowledgements]{The author is grateful to Guowei He and Paul Durbin for helpful discussions. The numerical computations were performed using Siyuan at the Center for High-Performance Computing, Shanghai Jiao Tong University.}
\backsection[Funding]{The author gratefully acknowledges financial support from the National Natural Science Foundation of China (nos.\ 12632010 and 12472226).}
\backsection[Declaration of interests]{The author reports no conflict of interest.}
\backsection[Data availability statement]{The numerical data supporting the findings of this study are available from the author upon reasonable request.}
\backsection[Author ORCID]{Zifei Yin \url{https://orcid.org/0000-0001-8302-6772}.}

\bibliographystyle{jfm}
\bibliography{refs}

\end{document}